\documentclass[runningheads]{llncs}

\usepackage[T1]{fontenc}
\usepackage{graphicx}
\usepackage{amssymb}
\usepackage{amsfonts}
\usepackage{amsmath}
\usepackage{algorithm}
\usepackage{algorithmicx}
\usepackage{algpseudocode}

\renewcommand{\algorithmicrequire}{\textbf{Input:}}
\renewcommand{\algorithmicensure}{\textbf{Output:}}

\begin{document}
\title{Contours of edge- or vertex-connected objects \\
in polygonal tilings \\
(Preprint, November 18, 2026)}
\author{Petra Wiederhold}
\institute{Centro de Investigaci\'on y de Estudios Avanzados (CINVESTAV-IPN) \\
Avenida I.P.N. 2508, Col. San Pedro Zacatenco, 07360 M\'exico, CDMX  \\
\email{petra.wiederhold@cinvestav.mx , pwiederhold@gmail.com} 
}

\maketitle  

\begin{abstract}
This paper provides theoretical foundations to determine the borders or boundaries of digital objects given as finite connected sets of convex tiles in a plane tiling modelled as an oriented adjacency graph. Connectivity in this graph relies on the edge- or vertex- adjacency, the orientation is given by the counterclockwise or clockwise order of all neighbours around each tile. Objects can have end tiles, narrow regions, and holes. The object border is described as a set of closed paths of object tiles, called contours, which generally are not digital Jordan curves. We determine the object contours via a border tracing algorithm and prove that each of these contours delimits the object with respect to a component of its complement, i.e., a hole or the background. Our analysis of contour properties illustrates the duality between the edge- and vertex- connectivities.
\end{abstract}

\section{Introduction}
\label{sec:introduction}

This works continues investigations from \cite{WiederholdMatos2025} to represent, determine and analyse borders of digital objects which are sets of polygonal tiles in the plane. The tiles are identified with the nodes of an adjacency graph, which additionally is equipped with an orientation, consisting of a cyclic ordering of the neighbours of each node. The digital plane commonly used to model the support of a two-dimensional digital image, representing the pixels as square tiles, and applying the counterclockwise or clockwise cyclic ordering of the 4- or 8-neighbours of each pixel, see \cite{GonzalezWoods4,GonzalezBookMatlab3,KletteZamperoni1996,KletRosDigGeometry2004,KongRosDigTop89,Kong2001,RosenfeldKak1982}, constitutes a well-known example of such oriented graph. 

Borders of digital objects, also called boundaries, contours, frontiers, or edges, are important structures used to describe, analyse, classify and recognize shapes and patterns, which is applied in digital image processing, computer vision, computer graphics and geometric modelling. In digital image processing, finding borders is aimed to separate objects from the image background, it represents one of the main image segmentation methods  \cite{GonzalezWoods4,GonzalezBookMatlab3,KletRosDigGeometry2004}.

Polygonal tilings have deserved notable interest since the beginning of digital image analysis for modelling digital objects in the plane. Although the standard model employs square grids or square tilings \cite{GonzalezWoods4,KletRosDigGeometry2004}, rectangular, hexagonal and triangular pixels have been used for many developments, for example, in \cite{Aman2023,Biswas2017,Deutsch1972,Nagy2023,Kardos2017,Palagyi2024,SklanskyKib1976,Turner2007,WiederholdMorales2009,Wiederhold_DAM2024}, see also the recent review \cite{Magillo-NewTrends}, numerous sources referenced in \cite{WiederholdMatos2025}, and \cite{Cicerone2021}, where individual robot movements are performed along the edges of a graph in modern robot swarm modelling.

In the previous work \cite{WiederholdMatos2025}, a general Border Tracing Algorithm for objects in polygonal tilings represented by oriented adjacency graphs was proposed for arbitrary adjacencies and orientations, a preliminary version for triangular tilings was studied in \cite{Wiederhold_CyS2025}. The resulting closed paths of tiles were called border meshes, due to the original development of oriented adjacency graphs to model digital planes in \cite{VossBuch1993,VossOldBuch}. Special border meshes were called contours in \cite{WiederholdMatos2025}, where it was proved that for a restricted type of edge- or vertex-connected object without holes, its contour delimits the whole object against the background. It is worth to mention that contours are special closed paths of object tiles in an adjacency graph, these paths generally are not simple, i.e., they are not digital Jordan curves.

The present article provides theoretical foundations for representing and finding the border of a connected object, which is identified as a finite subset of a plane tiling of convex polygons. This corresponds to work in a binary image whose elements are polygonal tiles, and which contains one object of interest. The tiling is modelled as an oriented adjacency graph, where the tiles provide the graph nodes. In contrast to our previous work \cite{WiederholdMatos2025}, an object now can have holes, hence its border is a set of contours. A contour is a special border mesh obtained via the Border Tracing Algorithm from \cite{WiederholdMatos2025}, which is highly efficient and has linear time complexity in dependence of the number of contour tiles. The present work is restricted to the vertex- and edge-adjacencies and the counterclockwise and clockwise orientations. Moreover, we use contrary adjacencies for the object and its complement, which is justified in the article. Under these conditions, we prove that for a connected object $\mathcal{C}$ in a polygonal tiling $\mathcal{T}$ and a component $\mathcal{D}$ of $\mathcal{T}\setminus\mathcal{C}$, which is a hole or the surrounding background of $\mathcal{C}$, the Border Tracing Algorithm finds a uniquely determined contour of $\mathcal{C}$ with respect to $\mathcal{D}$, which completely delimits the object from $\mathcal{D}$. The latter means that \textit{Cont} is unique and surrounds the entire object or the hole. The proofs of Theorems \ref{Thm:vertex-connected-obj-contour} and \ref{Thm:edge-connected-obj-contour} construct a closed weakly simple polygonal curve in $\mathbb{R}^2$, made of certain sides of contour tiles, which then is used to prove the contour uniqueness in Theorem \ref{Thm:contour-unique-equal-to-fr(D)}.

We show several contour properties that illustrate the duality between the vertex- and edge-connectivities. Due to Theorem \ref{Thm:contour-has-neighbour-outside}, an object tile belongs to the vertex- (resp., edge-) contour of $\mathcal{C}$ with respect to $\mathcal{D}$ if and only if it has an edge-(resp., vertex-) neighbour in $\mathcal{D}$. Proposition \ref{Prop:path-around-contour} constructs and studies a closed edge-(resp., vertex-) path that naturally accompanies and ``surrounds" each vertex- (resp., edge-) contour of $\mathcal{C}$ with respect to $\mathcal{D}$. This path results to be the reversed contour of $\mathcal{D}$ with respect to $\mathcal{C}$, in some sense that is detailed in Theorem \ref{Thm:contours-of-complement}.

In what follows, Section \ref{Sect:Preliminaries} contains preliminaries on tilings, oriented graphs and curves. Sections \ref{Sect:Adj-Obj-Hole} and \ref{Sect:Orientation} define and restrict objects, adjacencies and orientations used in this work. The Border Tracing Algorithm is explained in Section \ref{Sect:Border-tracing}. Section \ref{Sect:Contours} contains Theorems \ref{Thm:vertex-connected-obj-contour}, \ref{Thm:edge-connected-obj-contour} and \ref{Thm:contour-unique-equal-to-fr(D)}, which justifies the definition of contours. Section \ref{Sect:Properties-contours} deduces contour properties, and some conclusions complete the paper.

\section{Preliminaries}
\label{Sect:Preliminaries}

A graph $G=(V,A)$ is a structure consisting of a non-empty set $V$ of nodes equipped with an irreflexive symmetric binary relation $A$ on $V$; $A$ provides pairs of nodes called the edges of $G$. An edge $(a,b)\in A$ also is considered in the sense that both directed edges (i.e., ordered pairs) $(a,b)$ and $(b,a)$ belong to $G$. 

Distinct nodes $a,b\in V$ are called \textit{\textbf{adjacent}} or $A$-adjacent or \textit{\textbf{neighbours}} or $A$-neighbours, if $(a,b)\in A$. Any subset $S\subset V$ induces a subgraph of $G$ by restricting $A$ on $S\times S$. A \textbf{\textit{path}}
\footnote{The concept of path is used in a distinct manner in Graph Theory and in Digital Geometry. For the latter case, a path is defined as any sequence of nodes or points that successively are neighbours, for instance, in \cite{Rosenfeld70,AlexanderThaler1971} and the textbooks \cite{KletteZamperoni1996} (p. 385),  \cite{KletRosDigGeometry2004} (p. 127),  \cite{RosenfeldKak1982} (p. 206), \cite{PavlidisBook1982} (p. 134).}
 or $A$-path in $G$ is a sequence of nodes $(p_1, p_2, \cdots , p_n)$ such that $(p_i,p_{i+1})\in A$ for each $i=1,2, \cdots , n-1$. It is a \textit{\textbf{closed path}} if also $(p_n,p_1)\in A$, and a \textit{\textbf{simple path}} if it is closed and each of its nodes has exactly two neighbours in the path. Additionally, a single node is considered a (closed) path. A set $S\subset V$ is called \textbf{\textit{connected}} or $A$-connected if every two elements of $S$ are connected by a path in $S$. A subset $C\subset S\subset V$ is a \textit{\textbf{component}} or $A$-component of $S$ if it is connected, but for each $p\in (S\setminus C)$, $C\cup\{ p\}$ is not connected. A connected set has a unique component. If $S$ has at least two nodes, $p\in S$ is an \textit{\textbf{end node}} of $S$ if $p$ has exactly one neighbour in $S$. We only consider graphs where each node $p\in V$ has a finite number $v(p)$ of neighbours.
 

\begin{definition} (from \cite{VossBuch1993,VossOldBuch}) An \textbf{oriented graph} $(V,A,Z)$ consists of a graph $G=(V,A)$ and a set $Z= \{ z(p): p\in V\}$ called an \textbf{orientation} of $G$, where for every $p\in V$, $z(p)= (q_1, q_2, \cdots ,q_{v(p)})$ is a cyclic sequence of all its neighbours. For any oriented graph $(V,A,Z)$, if $t,s,r\in V$ with $t\neq s$, $s\neq r$, and $z(s)= (\cdots , t, r, \cdots  )$, the directed graph edge $(t,s)$ is called the \textbf{predecessor} of $(s,r)$, and $(s,r)$ is the \textbf{successor} of $(t,s)$. 
\label{Def:oriented-graph-predecessor-edge}
\end{definition}

Using the predecessor/successor relation, each directed edge of $(V,A,Z)$ generates an ordered sequence of directed edges, which is called a \textbf{\textit{mesh}} in \cite{WiederholdMatos2025,VossBuch1993}. Hence an oriented graph includes a set $M$ of meshes generated by $A$ and $Z$. A mesh is uniquely determined by each of its participating directed edges: for any directed edge $(p,q)$, $p$ can be located in the cyclic list $z(q)$, then the successor of $p$ in $z(q)$ provides the next node $r$, i.e., the mesh continues with the directed edge $(q,r)$, and so on. A mesh also can be seen as the path of nodes belonging to the participating edges. Under certain conditions, the meshes result as finite closed paths, which then are called cycles in \cite{KletRosDigGeometry2004}. Every directed edge of $G$ belongs to some mesh, which can pass several times through a node. For each two distinct nodes $p,q$ of $G$, the directed edges $(p,q)$ and $(q,p)$ may belong to distinct meshes, or to the same mesh. In a finite graph, each mesh is closed, i.e., the last directed edge coincides with the first one. It is possible that such mesh travels through the whole graph, containing the directed edges $(x,y)$ and $(y,x)$ for every $A$-neighbours $x,y\in V$, as examples in \cite{WiederholdMatos2025} illustrate. 

For an oriented graph $G=(V,A,Z,M)$, a proper subset $X$ of $V$ induces a subgraph by restricting $A$ on $X\times X$ and $Z$ by con\-strai\-ning all cyclic sequences $z(p)$ of $p\in X$ to contain only the neighbours of $p$ in $X$. The resulting subgraph $G'= (X, A_X, Z_X, M_X)$ has a node $p\in X$ such that $z'(p)$ in $G'$ is distinct from $z(p)$ in $G$, implying that $M_X\neq M$, as shown by examples in \cite{WiederholdMatos2025}. This justifies the following definition.

\begin{definition} Let $G=(V,A,Z,M)$ be an oriented graph and $X$ a proper subset of $V$. Any mesh of the induced subgraph $G'= (X, A_X, Z_X, M_X)$ that does not belong to $M$, is called a \textbf{border mesh} of $X$ (in $G$).
\label{Def:border-mesh}
\end{definition}

If $X$ is a finite proper subset of $V$ in $G=(V,A,Z,M)$ then each border mesh of $X$ is a finite closed $A$-path. A \textit{Border Tracing Algorithm} for any oriented graph $G=(V,A,Z,M)$ and finite subset $X\subset V$, which finds the border mesh determined by any $A$-neighbours $p\in X$ and $q\in (V\setminus X)$, was proposed and studied in
our previous work \cite{WiederholdMatos2025}, where the algorithm is applied to graphs whose nodes represent the elements of a polygonal tiling, and whose edges are generated by an adjacency relation.

For this, let a \textit{\textbf{polygonal tiling}} $\mathcal{T}$ in $\mathbb{R}^2$ be defined as a countable set of simple convex polygons named \textit{\textbf{tiles}}, whose union covers the plane, and where the intersection of any two distinct tiles, if it is not empty, is a common side of both tiles called an \textit{\textbf{edge}} of $\mathcal{T}$, or, is a point that is a common vertex of at least three tiles. Hence $\mathcal{T}$ is an infinite set. We suppose that every tile intersects only a finite number of other tiles; then $\mathcal{T}$ is an edge-to-edge polygonal tiling due to \cite{Gruenbaum}, called a mosaic in \cite{SklanskyKib1976}. 

Let the point set union of a set of tiles $\mathcal{C}\subset\mathcal{T}$ be denoted by 
$\vert\mathcal{C}\vert  = \{ p\in\mathbb{R}^2: p\in t\  \hbox{for a tile}\  t\in \mathcal{C}\}$, which is a subset of the Euclidean plane. We are particularly interested in $fr(\vert\mathcal{C}\vert ))$, being the topological frontier of $\vert\mathcal{C}\vert $ in $\mathbb{R}^2$.

This paper analyses curves belonging to $fr(\vert\mathcal{C}\vert )$ in $\mathbb{R}^2$, for special types of sets $\mathcal{C}\subset\mathcal{T}$. A \textit{curve} is understood as $\gamma = f([0,1])\subset\mathbb{R}^2$ with $f:[0,1]\subset\mathbb{R} \rightarrow\mathbb{R}^2$ being a continues function, the curve is \textit{closed} if $f(0)= f(1)$. We define a \textit{polygonal curve} $\gamma$ as a closed curve, where exist $n\in\mathbb{N}$ and $s_0$, $s_1$, $s_2,\cdots ,s_n\in \mathbb{R}$ with $s_0=0< s_1< \cdots <s_n=1$, such that for each $i\in\{ 1,2,\cdots ,n\}$, $f([s_{i-1},s_i])$ is a straight line segment.

A closed curve $\gamma $ is called \textit{simple} or \textit{Jordan curve} if $f$ is injective on $[0,1)$, i.e., $\gamma$ does not touch itself, excepting that its starting and ending points coincide. A Jordan curve encloses a bounded open region called interior and delimits an unbounded exterior. In particular, each $t\in\mathcal{T}$ is a bounded subset of $\mathbb{R}^2$ whose topological frontier $fr(t)$ is a polygonal Jordan curve composed of the straight line segments that are the sides of the polygon $t$. By the convexity of $t$, if $a,b$ are consecutive vertices of $t$ in counterclockwise (resp., clockwise) tracing $fr(t)$ then $t$ lies to the left (resp., to the right) of $\overrightarrow{ab}$, and some tile of $(\mathcal{T}\setminus \{ t\})$ lies to the right (resp., to the left) of $\overrightarrow{ab}$.

More generally, a weakly simple polygonal curve also is closed but can touch itself, although never transversely crosses itself. Due to \cite{Chang2014}, a polygonal curve $\gamma$ is \textit{weakly simple} if it can be transformed into a Jordan curve $\delta$ by an infinitesimal translation of finitely many vertices, which can be formalized as follows:

\begin{figure}
\centering
\includegraphics[height=2.5cm]{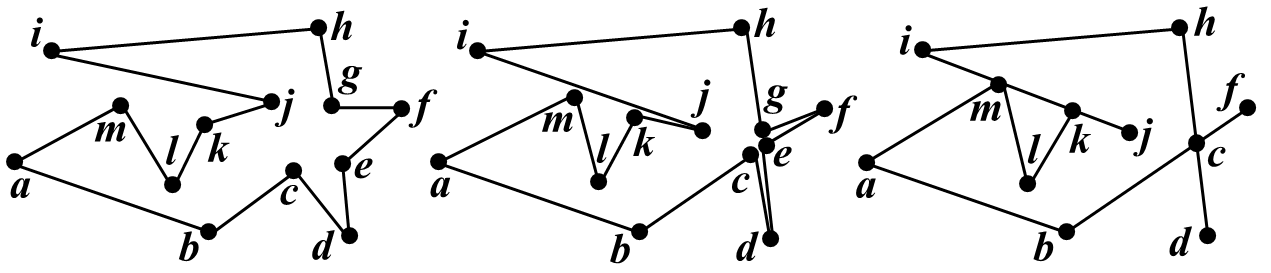}
\caption{From left to right: instances of a sequence of simple polygons that converges to a weakly simple polygon with a cyclic sequence of vertices given as $(a,b,c,d,c,f,c,h,i,j,k,l,m)$.}
\label{Fig:weakly-simple-polygon}
\end{figure}

\begin{definition}
\label{Def:weakly-simple}
(based on \cite{Chang2014}) A poly\-go\-nal curve $\gamma$ determined by $k\geq 3$ vertices $p_1,p_2, \cdots , p_k$ is called \textbf{weakly simple} if for any $\epsilon >0$, there exists a Jordan po\-ly\-go\-nal curve $\delta $ determined by $k$ vertices $q_1,q_2, \cdots , q_k$ such that for each $j\in\{ 1, 2, \cdots , k\}$, the Euclidean distance $d(p_j, q_j)$ is smaller than $\epsilon $. Additionally, a straight line segment $\overline{pq}$ is a weakly simple curve with the vertex sequence $(p,q)$.
\end{definition}

A weakly simple curve $\gamma$ also can be seen as the limit of a sequence of Jordan curves $\gamma _j$, where for finitely many curve points of $\gamma$, each of these points is the limit of a sequence of corresponding vertices of the curves $\gamma _j$ \cite{SklanskyKib1976,SklanskyChazHans1972}, see Figure \ref{Fig:weakly-simple-polygon}. Clearly any simple polygonal curve is weakly simple.

A polygonal Jordan curve $\gamma$ can be counterclockwise (resp., clockwise) traced in a unique way, such that the enclosed region lies on the left side (resp., right side) of each straight line segment of $\gamma$. This property is satisfied in a generalized sense if $\gamma$ is only weakly simple, then $\gamma$ may contain a straight line segment $s$, which is passed twice by $\gamma$. Such situation happens when $s$ belongs to a thin part of the enclosed region, such part lies only on the curve $\gamma$ but not (strictly) on one of its sides. A weakly simple curve $\gamma$ inherits its tracing from a Jordan curve $\delta$ that is arbitrarily near to $\gamma$ due to Definition \ref{Def:weakly-simple}. For a fixed tracing sense, a simple or weakly simple polygonal curve $\gamma $ can be represented by the finite cyclic ordered sequence of its vertices $(v_1, v_2, v_3, \cdots ,v_n)$, where a \textit{vertex} of $\gamma $ is given as a point $v_i\in \gamma $ such that the straight line segment $\overline{v_{i-1}v_{i+1}}$ (with index considered modulo $n$) does not belong to $\gamma $. We will also represent $\gamma $ by larger finite sequences of curve points, which include the vertices.

\section{Adjacencies, objects and holes}
\label{Sect:Adj-Obj-Hole}

The previous article \cite{WiederholdMatos2025} defines an adjacency $A$ on $\mathcal{T}$ as a symmetric binary relation satisfying certain properties, in particular, that adjacent tiles intersect each other, and that the graph $G= (\mathcal{T},A)$ is connected. Several adjacencies are applied to diverse polygonal tilings in \cite{WiederholdMatos2025}, together with a variety of orientations on $G$. In contrast, \textbf{the present work is restricted, assuming that $A$ is the edge- or the vertex-adjacency}, defined as follows:

\begin{definition} Let $\mathcal{T}$ be a polygonal tiling. Two distinct tiles $t_1, t_2\in \mathcal{T}$ are called \textbf{edge- ad\-ja\-cent} or \textbf{edge-neigh\-bours} if they share a common side, they are called \textbf{vertex- ad\-ja\-cent}  or \textbf{vertex-neigh\-bours} if they have a common vertex. 
\label{Def:polyg-edge-vertex-neighbours}
\end{definition}

As a result, the graph $(\mathcal{T},A)$ is connected, each node has finitely many neighbours, and the vertex-adjacency contains the edge-adjacency. Correspondingly, we will employ the concepts of edge-path, edge-connected, edge-component, vertex-path, vertex-connected and vertex-components. For the square tiling used to model digital images, the edge- and vertex-adjacencies are known as the 4- and 8-adjacencies \cite{KletRosDigGeometry2004}.

Note that for any finite subset $\mathcal{C}$ of the infinite set $\mathcal{T}$, the complement $(\mathcal{T}\setminus \mathcal{C} )$ has exactly one infinite component, for both the edge- and vertex-adjacencies. Eventually, it also has finite components, which motivates to define holes due to \cite{KletRosDigGeometry2004}:

\begin{definition}
A \textbf{(digital) object} is defined as any non-empty finite subset $\mathcal{C}$ of a po\-ly\-go\-nal tiling $\mathcal{T}$. For an object $\mathcal{C}$ and an adjacency $A$ on $\mathcal{T}$, the unique infinite $A$-component of $(\mathcal{T}\setminus \mathcal{C} )$ is called the $A$-\textbf{background} of $\mathcal{C}$ and denoted by $B(\mathcal{C})$. Any finite $A$-component of $(\mathcal{T}\setminus \mathcal{C} )$ is named an \textbf{\textbf{$A$-hole}} of $\mathcal{C}$.
\label{Def:object-background-hole}
\end{definition}

The $A$-background and the $A$-holes of $\mathcal{C}$ are distinct $A$-components of $(\mathcal{T}\setminus \mathcal{C} )$, hence they are pairwise disjoint. Accordingly, the terms of edge-background, vertex-background, edge-hole and vertex-hole will be used. Since any vertex-connected set can be decomposed into its edge-components, a vertex-hole is a union of edge-holes. So, if $\mathcal{C}$ has no edge-hole, i.e., $(\mathcal{T}\setminus \mathcal{C} )$ is edge-connected, then $\mathcal{C}$ has no vertex-hole.

It is well-known from classical works such as \cite{KongRosDigTop89,Kong2001,RosenfeldKak1982,Rosenfeld70,Rosenfeld73,Rosenfeld74,RosenfeldBook79}
and modern textbooks as \cite{KletRosDigGeometry2004} on digital image modelling, that on $(c\mathbb{Z})^2$, i.e., for square pixels, using the 4-connectivity for both an object and its complement, or, applying the 8-adjacency on both sets, cause diverse topological contradictions. The solution consists in employing contrary adjacencies for the ``foreground and background" of a binary image: $k$-connected objects are treated together with the $l$-components of their complements, where $(k,l)\in \{ (4,8), (8,4)\}$. This is related to digital Jordan curve theorems stating that any simple k-path separates the digital plane $(c\mathbb{Z})^2$ in exactly two l-components, which allows to consider the pairs $(8,4)$ and $(4,8)$ as ``good pairs of adjacencies" \cite{Kong2001,Rosenfeld70,Rosenfeld73}. 

In a much more general setting, a similar digital Jordan curve theorem is proved in \cite{Jonard2021}, essentially confirming that the edge- and vertex-adjacencies form a ``good pair" for a digital plane given as a locally finite tiling whose tiles are homeomorphic to closed disks. The result is deduced in \cite{Jonard2021} from properties of a cell complex, equivalently, of an open quotient of the Euclidean plane $\mathbb{R}^2$, naturally generated from the tiling. This quotient space was studied before as a digital plane model, for example, in \cite{WiederholdMorales2009}.

Motivated by these facts, \textbf{we will always use contrary adjacencies for objects and their complements}: an edge-connected (resp. vertex-connected) object will be studied together with its vertex-holes and vertex-background (resp., edge-holes and edge-background). So, background and holes of the same object are considered under the same adjacency $A'$. Hence, if $\mathcal{H}$ is an $A'$-hole of $\mathcal{C}$, any $A'$-path from some $t\in\mathcal{H}$ to some tile of $B(\mathcal{C})$ must contain a tile from $\mathcal{C}$; no $A'$-path can escape from a hole to the background without intersecting the object.

\section{Counterclockwise or clockwise orientation}
\label{Sect:Orientation}

Due to Definition \ref{Def:oriented-graph-predecessor-edge}, the adjacency graph $G= (\mathcal{T},A)$ can be enriched by an orientation $Z= \{ z(t): t\in \mathcal{T}\}$, which generates a set of meshes. For tiles $x,y,z\in \mathcal{T}$ with $x\neq y$, $y\neq z$, the directed edge $(x,y)$ is followed by $(y,z)$ if $z$ is the immediate successor of $x$ in $z(y)$. So, $(x,y)$ uniquely determines a mesh $((x,y), (y,z), \cdots )$, which also is representable as an $A$-path $(x,y,z,\cdots )$.
\textbf{The present paper only considers the counterclockwise and clockwise orientations}, defined below, for the adjacency graph $(\mathcal{T}, A)$ of a polygonal tiling $\mathcal{T}$, with $A$ being the edge- or vertex-adjacency.

\begin{definition}
$Z=\{ z(t): t\in \mathcal{T}\}$ is called the \textbf{\textit{counterclockwise orientation}} for $G = (\mathcal{T},A)$ if for every tile $t\in \mathcal{T}$, $z(t)$ corresponds to the cyclic order of all $A$-neighbours of $t$ in counterclockwise sense. This means for the edge-adjacency $A$ that all polygons $p_1, p_2, \cdots , p_m$, each one having exactly one side $s_i= p_i\cap t$, appear in $z(t)$ in such order that $(s_1, s_2, \cdots , s_m)$ describes a counterclockwise tracing of the Jordan curve $fr(t)$. If $A$ is the vertex-adjacency, the edge-neighbours of $t$ appear in $z(t)$ in this same way, but now, $z(t)$ contains all polygons intersecting $t$ in counterclockwise order. In particular, for each vertex $x$ of $t$, all polygons $q_1, q_2, \cdots , q_r$ sharing the vertex $x$ with $t$ (where $q_1$ and $q_r$ are edge-neighbours of $t$), appear in $z(t)$ as consecutive elements and such that for every $i\in\{ 1, \cdots , r-1\}$, $q_i$ and $q_{i+1}$ are edge-neighbours. Analogously, the \textbf{\textit{clockwise orientation}} for $G$ is defined.
\label{Def:counter-clock-orientation}
\end{definition}

\begin{figure}
\centering
\includegraphics[height=3cm]{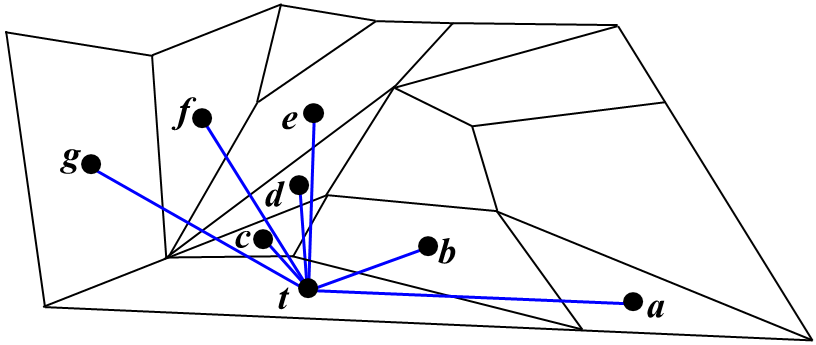}
\caption{Due to Definition \ref{Def:counter-clock-orientation} of the counterclockwise orientation, the vertex-neighbours of $t$ appear in $z(t)$ as $(a,b,c,d,e,f,g)$, which forms an edge-path. This does not depend on specific embeddings of the adjacency graph in $\mathbb{R}^2$. When representing the tiles by their centre points and the graph edges by straight line segments, $(a,b,e,d,f,c,g)$ is the counterclockwise order of these lines around $t$, which does not correspond to $z(t)$.} 
\label{Fig:orientation-def-example}
\end{figure}

If $G=(\mathcal{T}, A)$ is embedded in $\mathbb{R}^2$ such that each tile is represented by its centre point and each graph edge as a straight line segment joining neighbouring nodes, then, for many types of tilings and adjacencies, the counterclockwise (resp., clockwise) orientation due to Definition \ref{Def:counter-clock-orientation} is equivalent to that the order of the neighbours $q_1, q_2, \cdots , q_{v(t)}$ of any tile $t\in \mathcal{T}$ in $z(t)$ is due to the angular counterclockwise (resp., clockwise) order of the graph edges that connect $t$ with its neighbours. The latter property was used in the corresponding definition in \cite{WiederholdMatos2025}. In general, the equivalence of both definitions is not guaranteed, as illustrated in Figure \ref{Fig:orientation-def-example}. Our present Definition \ref{Def:counter-clock-orientation} relies on geometric properties of the tiling but does not depend on the representation of $G$ in $\mathbb{R}^2$.

\begin{figure}
\centering
\includegraphics[height=3.3cm]{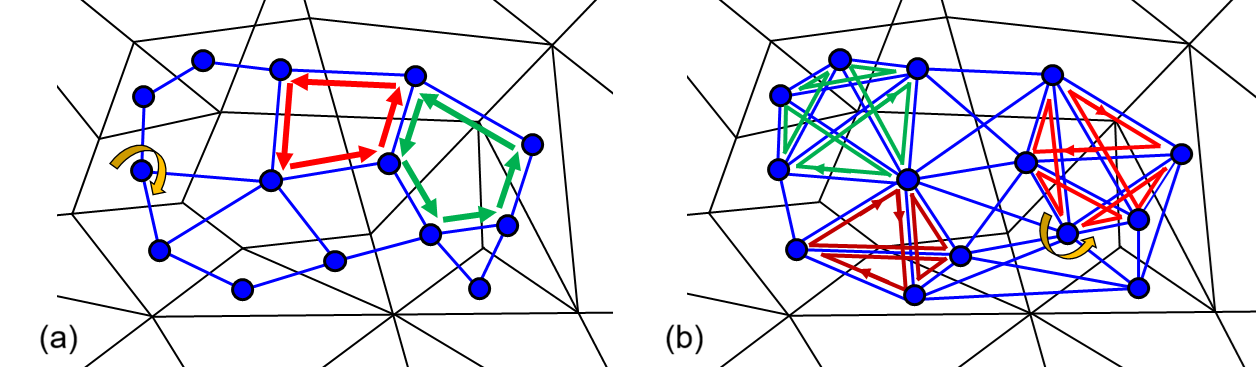}
\caption{(a) The edge-adjacency on a polygonal tiling generates a planar graph, whose nodes and edges are drawn in blue. The clockwise orientation generates meshes that circumscribe all graph faces, as those depicted by red and green arrows. (b) In the vertex-adjacency subgraph drawn in blue, the counterclockwise orientation generates the meshes depicted in red, green and brown colours.}
\label{Fig:counter-clock-orientation}
\end{figure}

For the edge-adjacency $A$, $G=(\mathcal{T}, A)$ is a \textit{planar graph} for any polygonal tiling, i.e., $G$ can be represented in the plane $\mathbb{R}^2$ such that every node is drawn as a point and each graph edge as a straight line segment connecting neighbours, where these segments do not intersect at points distinct from the nodes. For such an embedding, each mesh generated by the counterclockwise (resp., clockwise) orientation $Z$ surrounds a face of the graph $G$ in clockwise (resp., counterclockwise) sense, see Figure \ref{Fig:counter-clock-orientation}. This was the motivation in \cite{VossBuch1993,VossOldBuch} for the concept of ``mesh" as a new structure arising from a path ``like tangling a thread during knitting".  

Other adjacency graphs $G$ for $\mathcal{T}$ are not planar, so, the straight line segments in a drawing as mentioned above intersect each other also at points distinct from those that represent the tiles. For tilings with certain homogeneity properties (for example, that all tiles are congruent, or, they are of a few types and arranged in some ordered manner), the counterclockwise or clockwise orientation generates meshes that are of a few patterns repeating along the whole graph, which is illustrated by examples in \cite{WiederholdMatos2025}.

\section{Border tracing for objects of polygonal tiles}
\label{Sect:Border-tracing}

Since an object $\mathcal{C}$ is a proper subset of the infinite tiling $\mathcal{T}$, it induces a subgraph $(\mathcal{C} ,A_{\mathcal{C}},Z_{\mathcal{C}})$ of the oriented graph $(\mathcal{T} ,A,Z)$, such that the sets of meshes of both graphs result as distinct. Hence $\mathcal{C}$ has at least one border mesh.

Algorithm \ref{Alg:bound-tracing-for-z(p)} reports the \textbf{\textit{Border Tracing Algorithm}} from \cite{WiederholdMatos2025}, which is based on the ``Border Mesh Determination" from \cite{VossBuch1993}. The algorithm can be applied to any oriented graph $(\mathcal{T} ,A,Z)$, $Z=\{ z(t): t\in\mathcal{T}\}$, and object $\mathcal{C}\subset\mathcal{T}$ to trace the border mesh of $\mathcal{C}$ determined by arbitrary $A$-neighbours $p\in\mathcal{C}$ and $q\in (\mathcal{T}\setminus\mathcal{C})$. To find such $p$ and $q$, a finite set $\mathcal{N}\subset\mathcal{T}$ is needed with $\mathcal{C}\subset\mathcal{N}$ and surrounding the object, i.e., where all (including non-object) $A$-neighbours of all object tiles belong to $\mathcal{N}$. 

If $\mathcal{C}$ has at least two tiles, Algorithm \ref{Alg:bound-tracing-for-z(p)} returns an ordered cyclic list \textit{Cont} of tiles, which forms a border mesh of $\mathcal{C}$. For a single tile object $\mathcal{C}= \{ t\}$, the special result $\hbox{\textit{Cont}} = (t)$ is produced. 

\begin{algorithm}
\begin{algorithmic}[1]

\Require Object $\mathcal{C}\subset\mathcal{N}\subset\mathcal{T}$ ($\mathcal{N}$ finite), cyclic sequence $z(t)\in Z$ for each $t\in\mathcal{N}$.

\Ensure List \textit{Cont} of tiles forming a border mesh of $\mathcal{C}$.

\hrule
\Statex

\State \textbf{Step 1:} Via scanning of $\mathcal{N}$, find a pair of $A$-neighbours $t_0\in \mathcal{C}$ and $q\in (\mathcal{N}\setminus \mathcal{C})$. Initialize the list $\hbox{\textit{Cont}} =(t_0)$, set $t:= t_0$. If $\mathcal{C}= \{ t_0\}$ then STOP.

\State \textbf{Step 2:} Locate the tile $q$ in $z(t) = (q_1,q_2,\cdots , q_{v(t)})$. If $q=q_i$, $i\in\{ 1,2,\cdots , v(t)\}$, using the index modulo $(v(t)-1)$, inspect whether $q_{i+1}, q_{i+2}, q_{i+3}, \cdots $ belong to $\mathcal{C}$ or not.
If $q_j$ is the first tile found belonging to $\mathcal{C}$, set $t_1=q_j$, update the list \textit{Cont} to become $\hbox{\textit{Cont}} =(t_0, t_1)$.

\State \textbf{Step 3:} For the current list $\hbox{\textit{Cont}} = (t_0,$ $t_1,$ $t_2, \cdots ,$ $t_n)$, locate the tile $t_{n-1}$ in $z(t_n) = (q_1,q_2,\cdots , q_{v(t_n)})$. If $t_{n-1}=q_i$, $i\in\{ 1,2,\cdots , v(t_n)\}$, using the index modulo $(v(t_n)-1)$, examine whether $q_{i+1}, q_{i+2}, q_{i+3}, \cdots $ belong to $\mathcal{C}$ or not. If $q_j$ is the first tile found belonging to $\mathcal{C}$, set $t'=q_j$, then proceed to the End Condition Test. 
 
\State \textbf{End Condition Test:}

\If {$t'\neq t_0$} add $\, t'$ to the list \textit{Cont}, then go to Step 3.

\Else $\, $ (now $t'= t_0$) add $\, t'$ to the list \textit{Cont}. Then run Step 3 with the current list \textit{Cont} only to obtain a new next tile $\, t'\in\mathcal{C}$. Then,

\If {$t'=t_1$} remove the last tile from the list \textit{Cont}, then STOP.

\Else $\, $ add $\, t'$ to the list \textit{Cont}, then go to Step 3.

\EndIf
\EndIf
\end{algorithmic}
\caption{Border Tracing Algorithm for an object $\mathcal{C}$ in a polygonal tiling $\mathcal{T}$ represented by an oriented adjacency graph $G=(\mathcal{T}, A, Z)$.}
\label{Alg:bound-tracing-for-z(p)}
\end{algorithm}

Once having found $A$-neighbours $t_0\in \mathcal{C}$ and $q\in (\mathcal{N}\setminus \mathcal{C})$, Algorithm \ref{Alg:bound-tracing-for-z(p)} locates $q$ in $z(t_0)$ and examines, one by one, whether the tiles subsequent to $q$ in $z(t)$ belong to $\mathcal{C}$ or not. The first found object tile provides $t_1$, the directed edge $(t_0, t_1)$ determines the border mesh. For each last found tile $t_k$, $t_{k-1}$ is located in $z(t_k)$, then the algorithm inspects whether the tiles following $t_{k-1}$ in $z(t_k)$ belong to $\mathcal{C}$ or not, the first found object tile gives $t_{k+1}$, which is added to the list \textit{Cont}. The algorithm stops to return the complete border mesh when the first directed edge $(t_0, t_1)$ is found, again, i.e., when $t_{k+1}= t_0$ and $t_{k+2}= t_1$. 
The End Condition Test includes the possibly occurring case that the border mesh repeats the starting tile $t_0$ before ending, i.e., if $t_{k+1}= t_0$ and $t_{k+2}\neq t_1$, then border tracing is continued. 
The resulting border mesh is given as the output list of tiles \textit{Cont}, interpreted as cyclic sequence, which uniquely is determined by the directed edge $(t_0, t_1)$, as well as by any other pair $(t_k, t_{k+1})$ from the list \textit{Cont}.

\section{Contours for vertex- or edge-connected objects}
\label{Sect:Contours}

Under the conditions of the present work of considering only the edge- or vertex-adjacency and the counterclockwise or clockwise orientation, it was shown in \cite{WiederholdMatos2025} that the border mesh of certain type of hole-free connected object, obtained by Algorithm \ref{Alg:bound-tracing-for-z(p)} starting with edge-neighbours $t_0\in\mathcal{C}$ and $q\in (\mathcal{T}\setminus \mathcal{C})$, circumscribes the whole object. It was illustrated in \cite{WiederholdMatos2025} by examples that this property is not guaranteed when the algorithm starts with vertex-neighbours $t_0,q$ that are not edge-neighbours.  
 
\begin{figure}
\centering
\includegraphics[height=2.2cm]{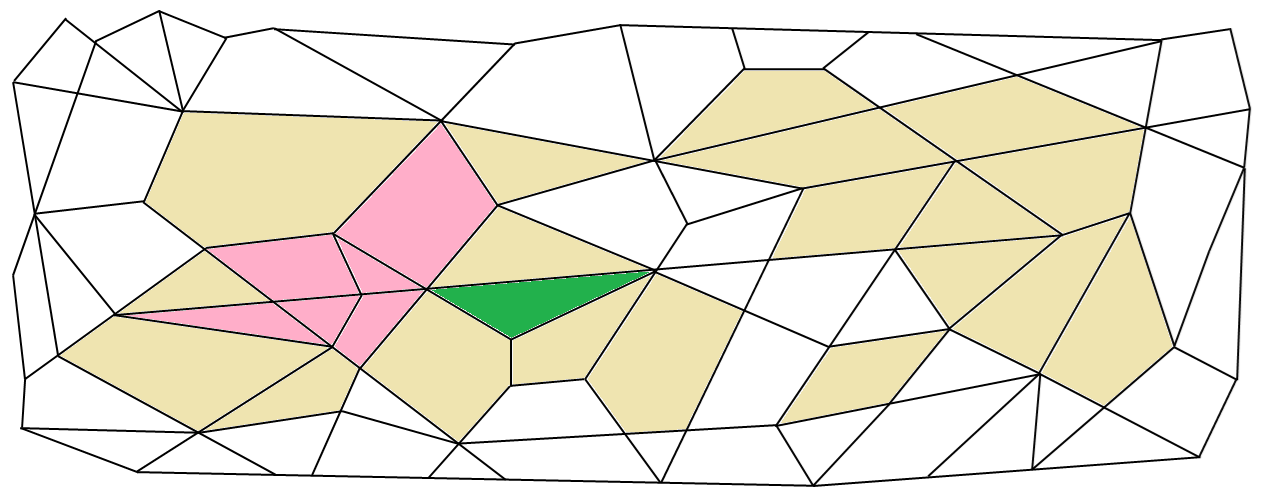}
\hskip0.2cm
\includegraphics[height=2.2cm]{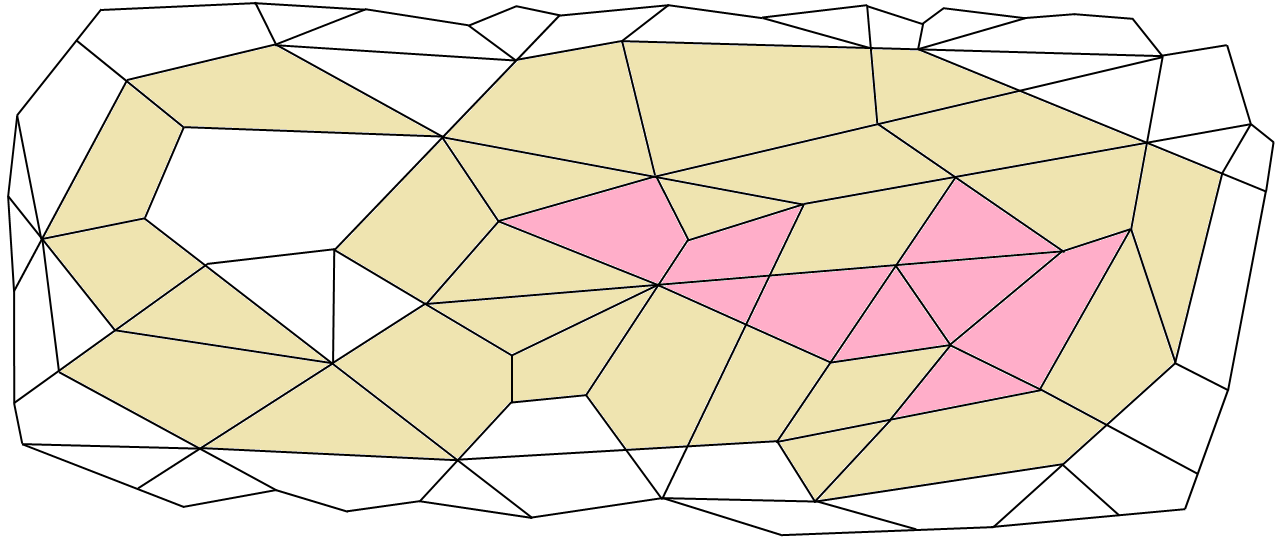}
\caption{A vertex-connected object with two edge-holes, illuminated in pink and green colours, and an edge-connected object with a vertex-hole shown in pink colour.}
\label{Fig:example-proof-vertex-edge-object}
\end{figure}

In the sequel, Algorithm \ref{Alg:bound-tracing-for-z(p)} will be applied to a vertex- or edge-connected object, to determine special border meshes, which delimit the object against its holes or the background. Since each $t\in\mathcal{T}$ is a simple polygon, its topological frontier $fr(t)$ is a polygonal Jordan curve in $\mathbb{R}^2$ made up of the sides of $t$. In consequence, the frontier $fr(\vert\mathcal{C}\vert ))$ of an object $\mathcal{C}$ is a union of polygonal curves consisting of sides of object tiles, each of ones also is a side of a non-object tile. The examples of Figure \ref{Fig:example-proof-vertex-edge-object} will illustrate the proofs of the following theorems.

\begin{theorem}
\label{Thm:vertex-connected-obj-contour}
Suppose that $G=(\mathcal{T},A,Z)$ is an oriented graph of a polygonal tiling $\mathcal{T}$ with the vertex-adjacency $A$ and the counterclockwise (resp., clockwise) orientation $Z$, $\mathcal{C}\subset \mathcal{T}$ is a vertex-connected object with at least two tiles, and $\mathcal{D}\subset \mathcal{T}$ is an edge-component of $(\mathcal{T}\setminus \mathcal{C})$.
Then Algorithm \ref{Alg:bound-tracing-for-z(p)}, working in $G$ but starting with edge-neighbours $t_0\in\mathcal{C}$ and $q\in\mathcal{D}$, delivers a uniquely defined border mesh $\hbox{\textit{Cont}} =(t_0, t_1, t_2, \cdots , t_n)$ of $\mathcal{C}$ with the following properties:

\noindent (1) \textit{Cont} provides a weakly simple polygonal curve $\gamma = \overrightarrow{a_1a_2}\cup \overrightarrow{a_2a_3} \cdots \overrightarrow{a_{k-1}a_k}\cup \overrightarrow{a_ka_1}$ of sides of object tiles. In fact, $\gamma = F_0 \cup F_1 \cup \cdots \cup F_n$ , where for each $i\in\{ 0,\cdots , n\}$, $F_i$ is a concatenation of sides of $t_i$ that are successive while counterclockwise (resp., clockwise) tracing the Jordan curve $fr(t_i)$.

\noindent (2) Representing $\gamma $ as the cyclic sequence of curve points $S=(a_1, a_2, a_3, \cdots , a_k)$, for $i\in\{ 1,2,\cdots ,k\}$, $\overline{a_i,a_{i+1}}$ is a common side of a tile $t\in \hbox{\textit{Cont}}$ and a tile $t'\in \mathcal{D}$, where $t$ lies to the left (resp. to the right) of $\overrightarrow{a_ia_{i+1}}$, and $t'$ lies to the right (resp. to the left) of $\overrightarrow{a_ia_{i+1}}$. If $\mathcal{D}$ is the edge-background of $\mathcal{C}$, $S$ represents a counterclockwise (resp., clockwise) tracing of $\gamma$. If $\mathcal{D}$ is an edge-hole of $\mathcal{C}$, $S$ indicates a clockwise (resp., counterclockwise) tracing of $\gamma$. 

\noindent (3) $\gamma \subset fr(\vert\mathcal{D}\vert )\cap fr(\vert\mathcal{C}\vert )$.

\noindent (4) If $t\in\hbox{\textit{Cont}}$ then $t$ belongs to $\mathcal{C}$ and has an edge-neighbour in $\mathcal{D}$.

\end{theorem}

\begin{figure}
\centering
\includegraphics[height=4.6cm]{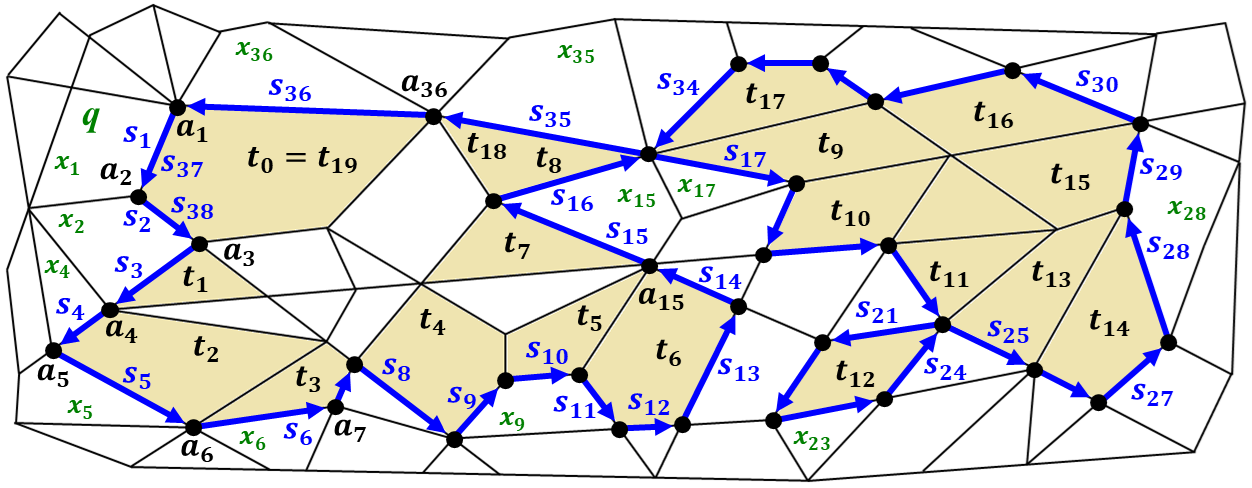}
\caption{A vertex-connected object with the border mesh $\hbox{\textit{Cont}} = (t_0, t_1, \cdots , t_{18})$ that delimits it from the background, illustrating the proof of Theorem \ref{Thm:vertex-connected-obj-contour}. The construction of $\gamma$ starts with $r_0 = 2$, $F_0 = s_1\cup s_2$, $r_1 = 1$, $F_1 = s_3$, $F_1$ begins at the vertex $a_3$. Then $r_2 = r_3 = r_4 = 2$, $F_2 = s_4\cup s_5$, $F_3 = s_6\cup s_7$, $F_4 = s_8\cup s_9$, $r_5 = 1$, $F_5 = s_{10}$, $r_6 = 4$, $F_6 = s_{11}\cup s_{12}\cup s_{13}\cup s_{14}$. Up to this step, $S= (a_1, a_2, \cdots , a_{15})$. Algorithm \ref{Alg:bound-tracing-for-z(p)} stops after confirming that $t_{19} = t_0$ and $t_{20}= t_1$. From $t_{19}$, we get $r_{18} = 1$, $F_{18} = s_{35}$ and $S = (a_1, \cdots , a_{36})$. Then $t_{20}$ provides $r_{19} = 3 > r_0$, $F_{19} = s_{36}\cup s_{37}\cup s_{38}$ and $S= (a_1, a_2, \cdots , a_{38}, a_{39})$. Updating $F_0 := F_{19}$ results in $F_0 = s_{36}\cup s_{37}\cup s_{38} = s_{36}\cup s_{1}\cup s_{2}$. Deleting the last point and the first two points ($r_0 =2$) from $S$, it becomes the final cyclic sequence $S= (a_3, a_4, a_5, a_6, \cdots , a_{37}, a_{38})$. Since $a_{37} =a_1$, $a_{38} = a_2$, $S =(a_1, a_2, a_3, a_4, \cdots , a_{35}, a_{36})$, which represents the counterclockwise traced curve $\gamma = F_0\cup F_1\cup \cdots \cup F_{18}$. The non-object tiles examined by Algorithm \ref{Alg:bound-tracing-for-z(p)} form a closed edge-path $p$ around \textit{Cont} that passes through $x_1, x_2 = x_3, x_4, x_5, x_6, x_7 = x_8, x_9 = x_{10} = x_{11}, \cdots , x_{36}$. This edge-path contains an additional vertex-neighbour of $t_2$ between $x_4$ and $x_5$, two additional vertex-neighbours of $t_3$ between $x_5$ and $x_6$, but $x_1$ and $x_2$ are consecutive in $p$, also $(x_{32}, x_{33}, x_{34}, x_{35})$ is a subpath of $p$.}
\label{Fig:vertex-obj-for-proof-outer-contour}
\end{figure}

\begin{proof}

Algorithm \ref{Alg:bound-tracing-for-z(p)}, starting with $t_0$ and $q$, finds the next tile $t_1\in\hbox{\textit{Cont}}$ and hence a unique border mesh \textit{Cont} determined by the directed graph edge $(t_0,t_1)$ \cite{WiederholdMatos2025}. We will construct $F_0, F_1, \cdots , F_n$ and $S$ from the tiles of \textit{Cont}. 

\noindent (a) Since $\mathcal{C}$ is finite, there exist edge-neighbours $t_0\in \mathcal{C}$ and $q\in \mathcal{D}$ if $\mathcal{D}$ is the background. If $\mathcal{D}$ is a hole, it is a non-empty finite set of tiles, hence there are edge-neighbours $q\in \mathcal{D}$ and $t_0\in (\mathcal{T}\setminus \mathcal{D})$. If $t_0$ would belong to another hole or to the background, $(t_0,q)$ would provide an edge-path from one of these edge-components to $\mathcal{D}$, which contradicts the definition of $\mathcal{D}$. Thus, $t_0\in\mathcal{C}$. The edge-neighbours $t_0$ and $q$ can be found by Algorithm \ref{Alg:bound-tracing-for-z(p)} via scanning an appropriate finite set $\mathcal{N}\supset\mathcal{C}$.

\noindent (b) First assume that $Z = \{ z(t): t\in\mathcal{T}\}$ is the counterclockwise orientation, then each $z(t) = (q_1, q_2, \cdots , q_{v(t)})$ is a cyclic sequence of all vertex-neighbours of $t$ in counterclockwise sense around $t$, due to Definition \ref{Def:counter-clock-orientation}.

\noindent (c) Let $s_1$ be the common side of $t_0$ and $q$. Denote the endpoints of $s_1$ by $a_1, a_2$, such that $t_0\in \hbox{\textit{Cont}}\subset \mathcal{C}$ lies to the left of $\overrightarrow{a_1a_2}$ and $q\in \mathcal{D}$ to the right. Then $\overrightarrow{a_1a_2}$ belongs to the counterclockwise tracing of the Jordan curve $fr(t_0)$. 
The side $s_1$ provides the first two points $a_1,a_2$ for the list $S$. In what follows, $S$ will be expanded step by step until reaching the final sequence $S=(a_1, a_2, a_3, \cdots , a_k)$, which will be cyclic. For each $i\in\{ 1, 2, \cdots , k\}$, $a_i, a_{i+1}\in S$ will denote the endpoints of a side of an object tile $t$, such that $t$ lies to the left of $\overrightarrow{a_i a_{i+1}}$ and some non-object tile to the right. 

\noindent (d) The next tile $t_1\in\hbox{\textit{Cont}}$ exists because $\mathcal{C}$ is vertex-connected and has at least two tiles. To find $t_1$, Algorithm \ref{Alg:bound-tracing-for-z(p)} locates $q$ in $z(t_0) = (q_1 =q, q_2, \cdots , q_{v(t_0)})$, then examines $q_2, q_3, \cdots $, until detecting $t_1$ as the first object tile: $q_2, \cdots , q_{j-1} \not\in \mathcal{C}$ but $t_1= q_j$ for some $j\geq 2$. The directed graph edge $(t_0,t_1)$ uniquely determines the border mesh $\hbox{\textit{Cont}} =(t_0, t_1, t_2, \cdots , t_n)$, which will be found by the algorithm. 

While examining $z(t_0)$, let the sides of $t_0$ which also belong to some tile of $\{ q=q_1, q_2, q_3, \cdots , q_{j-1}\}$, be listed as $s_1, s_2, \cdots , s_{r_0}$, until $s_{r_0+1}$ is not a side of $t_0$ but is a common side of $q_{j-1}$ and $t_1$. Then $s_1= t_0\cap q$, which implies $r_0\geq 1$, and, $s_1, s_2, \cdots , s_{r_0}$ are subsequent sides in counterclockwise tracing the Jordan curve $fr(t_0)$. For $i\in\{ 1,2,\cdots , r_0\}$, let $x_i\in\{ q_1, q_2, q_3, \cdots , q_{j-1}\}$ be the tile that satisfies $s_i= x_i\cap t_0$, and define $x_{r_0+1} = q_{j-1}$. Then $x_1 = q$ and $s_{r_0+1}= t_1\cap x_{r_0+1}$. Collecting the endpoints of $s_1, s_2, \cdots , s_{r_0}$ in $S$, it becomes the ordered sequence $S=(a_1, a_2, \cdots , a_{r_0}, a_{r_0+1})$, which indicates a tracing of the curve $F_0 = s_1\cup s_2\cup s_3\cup \cdots \cup s_{r_0}$. See Figure \ref{Fig:vertex-obj-for-proof-outer-contour} for an example. 

Due to the orientation $Z$, $w= (q=q_1, q_2, \cdots , q_{j-1}, q_j=t_1)$ forms an edge-path, which travels through $q= q_1 = x_1, x_2, \cdots , x_{r_0}, x_{r_0+1}= q_{j-1}$, where for $i\in\{ 1,2,\cdots , r_0\}$, all tiles eventually appearing in $w$ between $x_i$ and $x_{i+1}$ share the vertex $a_{i+1}$. Since $q=q_1, \cdots , q_{j-1}\not\in\mathcal{C}$ and $q\in \mathcal{D}$, all these tiles belong to the same edge-component $\mathcal{D}$ of $(\mathcal{T}\setminus \mathcal{C} )$. In particular, $x_{r_0+1}\in\mathcal{D}$, which is an edge-neighbour of $t_1$.

\noindent (e) Now let $m\geq 1$. The current last tile $t_m$ of \textit{Cont} already provided $r_{m-1}\geq 1$, $F_{m-1} =$ $s_{r_0+r_1+\cdots +r_{m-2}+1}\cup $ $s_{r_0+r_1+\cdots +r_{m-2}+2}\cup $ $\cdots \cup $ $s_{r_0+r_1+\cdots +r_{m-2}+r_{m-1}}$ and the tiles $x_i\in\mathcal{D}$ satisfying $x_i\cap t_{m-1} = s_i$, for $i\in\{ r_0+r_1+\cdots +r_{m-2}+1, r_0+r_1+\cdots +r_{m-2}+2, \cdots , r_0+r_1+\cdots +r_{m-2}+r_{m-1}\}$. Even we have $x_{r_0+r_1+\cdots +r_{m-1}+1} \in\mathcal{D}$, which is the last tile in $z(t_{m-1})$ just before $t_m$ and shares the side $s_{r_0+r_1+\cdots +r_{m-1}+1}$ with $t_m$.

To determine $t_{m+1}\in\hbox{\textit{Cont}}$, Algorithm \ref{Alg:bound-tracing-for-z(p)} locates $t_{m-1}$ in $z(t_m)$. Denoting now the vertex-neighbours of $t_m$ by $q_i$'s, $z(t_m) = (t_{m-1} = q_1, q_2, \cdots , q_{v(t_m)})$. Then $q_2, q_3, \cdots $ are examined until $t_{m+1}$ is detected as the first object tile. The first tiles in $z(t_m)$ are given as $q_1 = t_{m-1}$, followed by non-object tiles until $x_{r_0+r_1+\cdots +r_{m-1}+1}$ appears, which is an edge-neighbour of $t_m$. Eventually $x_{r_0+r_1+\cdots +r_{m-1}+1}=q_2$, but if not, then all tiles between $t_{m-1}$ and $x_{r_0+r_1+\cdots +r_{m-1}+1}$ in $z(t_m)$ share the vertex $a_{r_0+r_1+\cdots +r_{m-1}+1}$ with $t_{m-1}$, $x_{r_0+r_1+\cdots +r_{m-1}+1}$ and $t_m$. Therefore, it exists $j\geq 3$ such that $q_2, \cdots , q_{j-1} \not\in \mathcal{C}$ but $q_j = t_{m+1}$. As a special case, if $q_2, \cdots , q_{v(t_m)}$ all are non-object tiles then Algorithm \ref{Alg:bound-tracing-for-z(p)} finds $t_{m+1}= q_{v(t_m)+1} = q_1 = t_{m-1}$, i.e., $t_m$ is an end tile of $\mathcal{C}$.

While inspecting $q_2, q_3, \cdots , q_{j-1}$, list the sides common to $t_m$ and some tile of $\{ q_2, q_3, \cdots , q_{j-1}\}$ as $s_{r_0+r_1+\cdots +r_{m-1}+1},$ $s_{r_0+r_1+\cdots +r_{m-1}+2},$ $\cdots ,$ $s_{r_0+r_1+\cdots +r_{m-1}+r_m}$, which are
subsequent in counterclockwise tracing $fr(t_m)$, until $s_{r_0+r_1+\cdots + r_{m-1} +r_m +1}$ does not belong to $t_m$ but is a common side of $q_{j-1}$ and $t_{m+1}$. Since $s_{r_0+r_1+\cdots +r_{m-1}+1}$ had been previously found as the common side of $t_m$ and the tile preceding $t_m$ in $z(t_{m-1})$, it follows $r_m\geq 1$.

For $i\in\{ r_0+r_1+\cdots +r_{m-1}+1$, $r_0+r_1+\cdots +r_{m-1}+2,$ $\cdots ,$ $r_0+r_1+\cdots +r_{m-1}+r_m\}$, let $x_i\in \{q_2, q_3, \cdots , q_{j-1} \}$ be the non-object tile satisfying that $s_i= t_m\cap x_i$ (in fact, we already have $x_{r_0+r_1+\cdots +r_{m-1}+1}$ from the previous step), and define $x_{r_0+r_1+\cdots +r_{m-1}+r_m+1} = q_{j-1}$. Then $s_{r_0+r_1+\cdots +r_{m-1}+r_m+1}=$  $t_{m+1}\cap x_{r_0+r_1+\cdots +r_{m-1}+r_m+1}$.

Adding the endpoints of $s_{r_0+r_1+\cdots +r_{m-1}+1}$, $s_{r_0+r_1+\cdots +r_{m-1}+2}$, $\cdots $, $s_{r_0+r_1+\cdots +r_{m-1}+r_m}$ to $S$, we obtain $S=$ $(a_1, a_2, \cdots ,$  $a_{r_0},$ $a_{r_0+1},$ $a_{r_0+2}, \cdots ,$ $a_{r_0+r_1},$ $a_{r_0+r_1+1},$ $\cdots ,$ $a_{r_0+r_1+r_2},$ $a_{r_0+r_1+r_2+1},$ $\cdots ,$ $a_{r_0+r_1+\cdots +r_m},$ $a_{r_0+r_1+\cdots +r_m+1})$, such that the concatenation $\overrightarrow{a_{r_0+r_1+\cdots +r_{m-1}+1}a_{r_0+r_1+\cdots +r_{m-1}+2}}$ $\cup $ $\cdots $ $\cup $ $\overrightarrow{a_{r_0+r_1+\cdots +r_{m-1}+r_m}a_{r_0+r_1+\cdots +r_{m-1}+r_m+1}}$ describes a tracing of $F_m =$ $s_{r_0+r_1+\cdots +r_{m-1}+1}$ $\cup $ $s_{r_0+r_1+\cdots +r_{m-1}+2}$ $\cup \cdots \cup $ $s_{r_0+r_1+\cdots +r_{m-1}+r_m}$. The vertex $a_{r_0+r_1+\cdots +r_{m-1}+1}$ is common to $t_{m}$ and $t_{m-1}$, hence it connects $F_{m-1}$ and $F_m$. Therefore, $S$ now represents a tracing of the curve $F_1\cup F_2\cup \cdots \cup F_m$, where $F_m$ consists of $r_m\geq 1$ sides that contribute to the curve $\gamma$. 

The orientation $Z$ guaranties that $w= (t_{m-1} = q_1, q_2, \cdots , q_{j-1}, q_j = t_{m+1})$ forms an edge-path that passes through $x_{r_0+r_1+\cdots +r_{m-1}+1},$ $x_{r_0+r_1+\cdots +r_{m-1}+2},$ $\cdots ,$ $x_{r_0+r_1+\cdots +r_{m-1}+r_m},$ $x_{r_0+r_1+\cdots +r_{m-1}+r_m+1}= q_{j-1}$, where for $i\in\{ 1,2,\cdots , r_m\}$, all tiles eventually lying in $w$ between $x_{r_0+r_1+\cdots +r_{m-1}+i}$ and $x_{r_0+r_1+\cdots +r_{m-1}+i+1}$ share the vertex $a_{i+1}$. Since $q_2, \cdots , q_{j-1}\not\in\mathcal{C}$ and $x_{r_0+r_1+\cdots +r_{m-1}+1}\in\mathcal{D}$, all these tiles belong to the same edge-component $\mathcal{D}$ of $(\mathcal{T}\setminus \mathcal{C} )$. In particular, $x_{r_0+r_1+\cdots +r_{m-1}+r_m+1}\in\mathcal{D}$, which is an edge-neighbour of $t_{m+1}$. 

\noindent (f) When Algorithm \ref{Alg:bound-tracing-for-z(p)} stops after confirming $t_{n+1}= t_0$ and $t_{n+2}= t_1$, $F_{n+1}$ can be constructed from $t_{n+2}$: $F_{n+1} =$ $s_{r_0+r_1+\cdots +r_{n}+1}$ $\cup $ $s_{r_0+r_1+\cdots +r_{n}+2}$ $\cup \cdots \cup $ $s_{r_0+r_1+\cdots +r_{n}+r_{n+1}}$ with $r_{n+1}\geq 1$. The vertex $a_{r_0+r_1+\cdots +r_{n}+1}$ is the endpoint of $F_{n}$ and the starting point of $F_{n+1}$, whereas $a_{r_0+r_1+\cdots +r_{n}+r_{n+1}+1}$ connects $F_{n+1}$ and $F_{n+2}$. By the uniqueness of the border mesh \textit{Cont}, $F_{n+2} = F_1$, hence $a_{r_0+r_1+\cdots +r_{n}+r_{n+1}+1} = a_{r_0+1}$. 

\begin{figure}
\centering
\includegraphics[height=4.5cm]{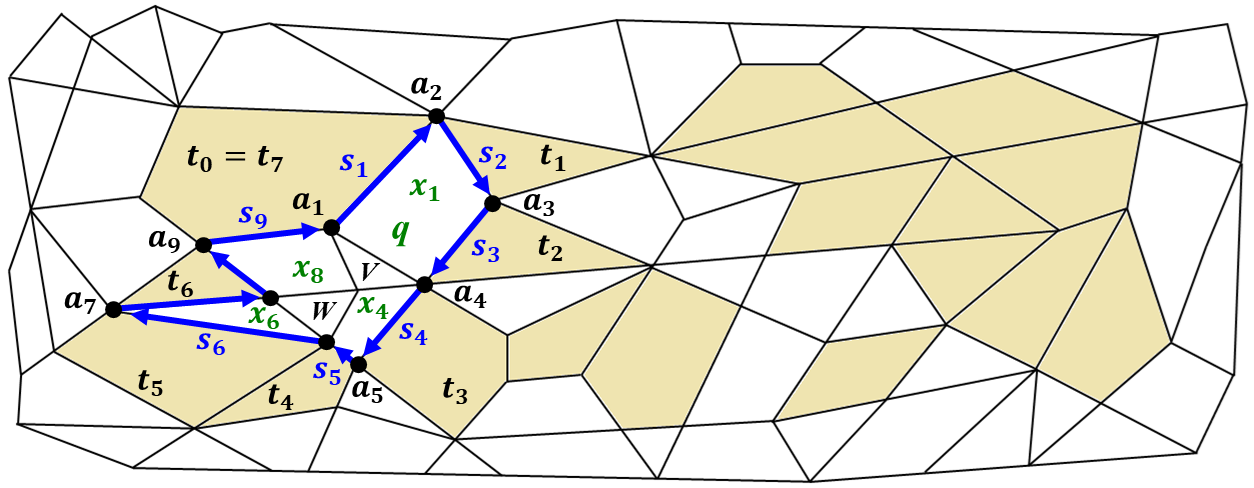}
\caption{The object from Figure \ref{Fig:vertex-obj-for-proof-outer-contour} with the border mesh that delimits it from an edge-hole. To illustrate the proof of Theorem \ref{Thm:vertex-connected-obj-contour}, $r_0 = r_1 = \cdots = r_5 = 1$, $F_0 = s_1$, $F_1 = s_2$, $F_2 = s_3$, $F_3= s_4$, $F_4= s_5$, $F_5= s_6$, and $r_6 = 2$, $F_6 = s_7\cup s_8$ is obtained from $t_7 = t_0$. Up to this step, $S = (a_1, a_2, \cdots , a_9)$. Then $t_8 = t_1$ provides $r_7 = 2 >r_0$ and $S = (a_1, a_2, \cdots , a_9, a_{10} = a_1, a_{11}= a_2)$. Updating $F_0 := F_7$ gives $F_0 = s_9\cup s_{10} = s_9\cup s_1$. Deleting the last and the first point from $S$ produces the final cyclic sequence $S = (a_2, a_3, \cdots , a_9, a_1) = (a_1, a_2, a_3, \cdots , a_9)$, representing a clockwise tracing of $\gamma = F_0\cup $ $F_1\cup $ $\cdots\cup F_6$. The non-object tiles examined by Algorithm \ref{Alg:bound-tracing-for-z(p)} form a closed edge-path in $\mathcal{D}$ given as $p= (q=x_1 = x_2 = x_3, V, x_4 = x_5, W, x_6 = x_7, W, x_8 = x_9, V)$, $V$ is a vertex-neighbour of $x_3$ and $x_4$ and also of $x_9$ and $x_1$.}
\label{Fig:vertex-obj-for-proof-inner-contours}
\end{figure}

Since the starting tile $q$ was any edge-neighbour of $t_0$, $s_1$ possibly does not coincide with $s_{r_0+r_1+\cdots +r_{n}+1}$, implying $F_{n+1}\neq F_0$. Nevertheless, the $r_0$ sides of $t_0$ used in (d) to form $F_0$, appear as the last sides within the $r_{n+1}$ sides forming $F_{n+1}$. Therefore, $F_0$ has to be updated as $F_0 := F_{n+1}$. After adding the endpoints of the sides of $F_{n+1}$ to $S$, it corresponds to a closed curve, where the last point $a_{r_0+r_1+\cdots +r_{n}+r_{n+1}+1}$ and the first points $a_1, a_2, \cdots , a_{r_0}$ are repeated, so, these need to be deleted from $S$. As a result, $S$ becomes the cyclic sequence
$S = (a_{r_0+1}$, $a_{r_0+2},$ $\cdots ,$ $a_{r_0+r_1},$ $a_{r_0+r_1+1},$ $\cdots ,$ $a_{r_0+r_1+r_2},$ $a_{r_0+r_1+r_2+1},$ $\cdots ,$ $a_{r_0+r_1+\cdots +r_n},$
 $a_{r_0+r_1+\cdots +r_n+1},$ $a_{r_0+r_1+\cdots +r_n+2},$ $\cdots ,$ $a_{r_0+r_1+\cdots +r_n+r_{n+1}})$, which represents the closed polygonal curve $\gamma =$ $F_1\cup \cdots \cup $ $F_{n}$ $\cup F_0$ that contains $r_1 +r_2 + \cdots + r_n + r_{n+1}$ sides of object tiles. Figures \ref{Fig:vertex-obj-for-proof-outer-contour} and \ref{Fig:vertex-obj-for-proof-inner-contours} illustrate the construction of $\gamma$.

\noindent (g) By construction, $\gamma$ is a polygonal weakly simple curve consisting of sides of tiles. Each such side belongs to a tile of $\mathcal{C}\subset (\mathcal{T}\setminus \mathcal{D})$ and to a tile of $\mathcal{D}$, hence $\gamma \subset fr(\vert\mathcal{D}\vert )\cap fr(\vert\mathcal{C}\vert )$ which proves (3). $S$ contains all endpoints of these sides and indicates a tracing of $\gamma$. For each $a_i, a_{i+1}\in S$, an object tile lies to the left of $\overrightarrow{a_ia_{i+1}}$, and a tile of $\mathcal{D}$ to the right. The construction also ensures that each curve $F_i$, $i\in\{ 0,1,\cdots ,n\}$, is a part of the Jordan curve $fr(t_i)$, and, that tracing $F_i$ due to the corresponding part of $S$ belongs to the counterclockwise tracing of $fr(t_i)$. This implies that $\gamma$ is counterclockwise traced if $\mathcal{D}$ is the background of $\mathcal{C}$, but clockwise traced if $\mathcal{D}$ is an edge-hole of $\mathcal{C}$, which completes the proof of (1) and (2) for the counterclockwise orientation $Z$. Every $t\in\hbox{\textit{Cont}}$ is an object tile, and, it was explicitly shown above in (d),(e) that $t$ has an edge-neighbour in $\mathcal{D}$, which confirms (4).

\noindent (h) The whole proof under the assumption that $Z = \{ z(t): t\in\mathcal{T}\}$ is the clockwise orientation, would be analogous. It is important then to start with denoting the endpoints of $s_1$, being the common side of $t_0$ and $q$, by $a_1, a_2$, such that $t_0$ lies to the right of $\overrightarrow{a_1a_2}$ and $q$ to the left. Then $\overrightarrow{a_1a_2}$ belongs to the clockwise traced Jordan curve $fr(t_0)$. The construction continues such that for each $a_j,a_{j+1}\in S$, an object tile lies to the right of $\overrightarrow{a_ja_{j+1}}$ and a non-object tile to the left. As a result, $S$ indicates a tracing for each curve $F_i$, $i\in\{ 0,1,\cdots ,n\}$, as belonging to the clockwise tracing of the Jordan curve $fr(t_i)$.

\end{proof}

Now, an edge-connected object is considered, where the vertex-components of its complement define the background and holes.

\begin{theorem}
\label{Thm:edge-connected-obj-contour}
Assume that $G=(\mathcal{T},A,Z)$ is an oriented graph of a polygonal tiling $\mathcal{T}$ with the edge-adjacency $A$ and the counterclockwise (resp., clockwise) orientation $Z$, $\mathcal{C}\subset \mathcal{T}$ is an edge-connected object with at least two tiles, and $\mathcal{D}\subset \mathcal{T}$ is a vertex-connected component of $(\mathcal{T}\setminus \mathcal{C} )$.
Then Algorithm \ref{Alg:bound-tracing-for-z(p)}, working in $G$ and starting with $t_0\in\mathcal{C}$ and $q\in\mathcal{D}$, delivers a uniquely defined border mesh $\hbox{\textit{Cont}} =(t_0, t_1, t_2, \cdots , t_n)$ of $ \mathcal{C}$ with the following properties:

\noindent (1) \textit{Cont} provides a weakly simple polygonal curve $\gamma = F_0 \cup F_1 \cup \cdots \cup F_n$ , where for each $i\in\{ 0, 1, \cdots , n\}$, $F_i$ is either a vertex of the tile $t_i$ or a union of sides of $t_i$, which are successive while counterclockwise (resp., clockwise) tracing the Jordan curve $fr(t_i)$.

\noindent (2) $\gamma $ can be represented by a cyclic sequence of curve points $S=(a_1, a_2, a_3, \cdots , a_k)$, where for $i\in\{ 1,2,\cdots ,k\}$, $\overline{a_ia_{i+1}}$ is a common side of a tile $t\in \hbox{\textit{Cont}}$ and a tile $t'\in \mathcal{D}$, $t$ lies to the left (resp. to the right) of $\overrightarrow{a_ia_{i+1}}$, and $t'$ lies to the right (resp. to the left) of $\overrightarrow{a_ia_{i+1}}$. If $\mathcal{D}$ is the vertex-background of $\mathcal{C}$, $S$ represents a counterclockwise (resp., clockwise) tracing of $\gamma$. If $\mathcal{D}$ is a vertex-hole of $\mathcal{C}$, $S$ indicates a clockwise (resp., counterclockwise) tracing of $\gamma$. 

\noindent (3) $\gamma \subset fr(\vert\mathcal{D}\vert )\cap fr(\vert\mathcal{C}\vert )$.

\noindent (4) If $t\in\hbox{\textit{Cont}}$ then $t$ belongs to $\mathcal{C}$ and has a vertex-neighbour in $\mathcal{D}$.

\end{theorem}

\begin{figure}
\centering
\includegraphics[height=4.9cm]{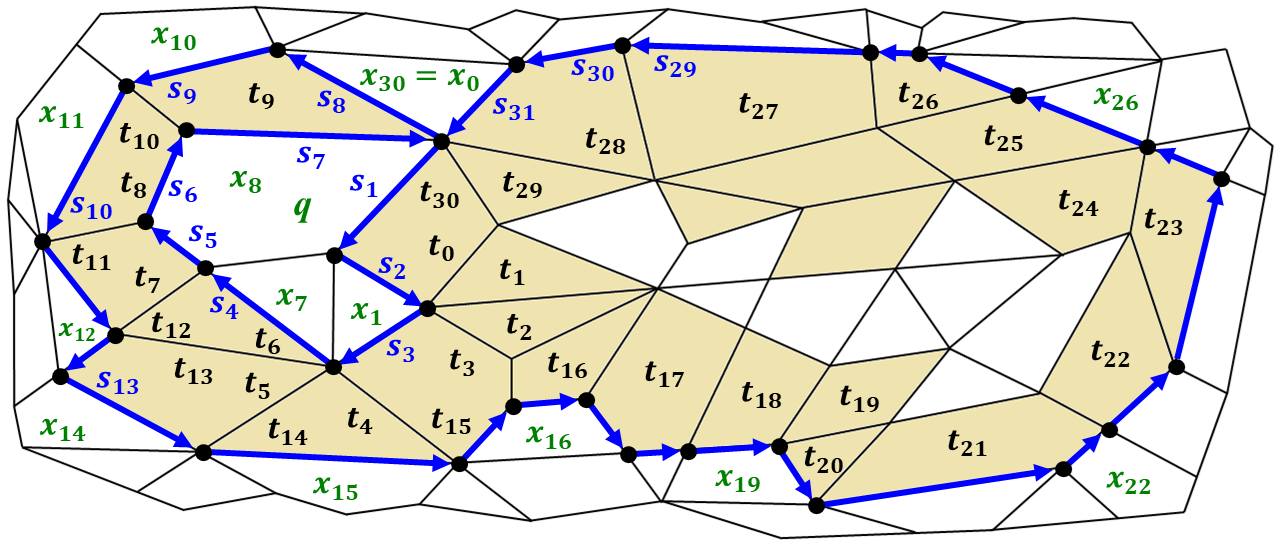}
\caption{As illustration of the proof of Theorem \ref{Thm:edge-connected-obj-contour}, the border mesh $\hbox{\textit{Cont}} = (t_0, t_1, \cdots , t_{29})$ delimits the edge-connected object against its vertex-background. The construction of $\gamma$ starts with $r_0 = 2$, $F_0 = s_1\cup s_2$, $S= (a_1, a_2, a_3)$. Then, for $m=1$ and $m=2$, $t_2$ and $t_3$ provide $r_1 = r_2 =0$, $F_1 = F_2= \{ a_3\}$, $S$ is not updated. For $m=3$, $t_4$ generates $r_3 =1$, $F_3 = s_3$, $a_4$ is added to $S$. For $m=8$, $t_9$ contributes $r_8 =1$, $F_8 = s_6$, $a_6$ is added to $S$. For $m=9$, $t_{10}$ gives $r_9 =3$, $F_9 = s_7\cup s_8\cup s_9$, the points $a_7, a_8, a_9$ are added to $S$. Algorithm \ref{Alg:bound-tracing-for-z(p)} stops after confirming that $t_{30} = t_0$ and $t_{31}= t_1$. From $t_{30}$, we get $r_{29} = 0$, $F_{29} = \{ a_{32}\} = \{ a_1\}$, $S$ remains with last vertex $a_{32}$. Then $t_{31}$ provides $r_{30} = 2 =r_0$, $F_{30} = s_{32}\cup s_{33} = s_{1}\cup s_{2} = F_0$ (no update is needed) and $S= (a_1, a_2, \cdots , a_{33}, a_{34})$, where  $a_{32} = a_1$, $a_{33} = a_2$, $a_{34} = a_3$. Deleting the last point and the first $r_0 =2$ points from $S$, it becomes the final cyclic sequence $S= (a_3, a_4, \cdots , a_{32}, a_{33})$ $= (a_3, a_4, \cdots , a_{31}, a_{1}, a_{2})$ $ = (a_1, a_2, a_3, a_4, \cdots , a_{31})$, which represents the counterclockwise traced curve $\gamma = F_0\cup F_1\cup \cdots \cup F_{29}$. The non-object tiles inspected by Algorithm \ref{Alg:bound-tracing-for-z(p)} form a closed vertex-path $p$ that passes through $x_1 = x_2 = \cdots = x_6$, $x_7$, $x_8 = x_9$, $x_{10}$, $\cdots $, $x_{30} = x_0$. There is an edge-neighbour of $t_9$ between $x_9$ and $x_{10}$ in $p$, and, the  edge-neighbour $q$ of $t_0$ lies between $x_0$ and $x_1$ in $p$, for example.}
\label{Fig:edge-obj-for-proof-outer-contour}
\end{figure}

\begin{figure}
\centering
\includegraphics[height=4.9cm]{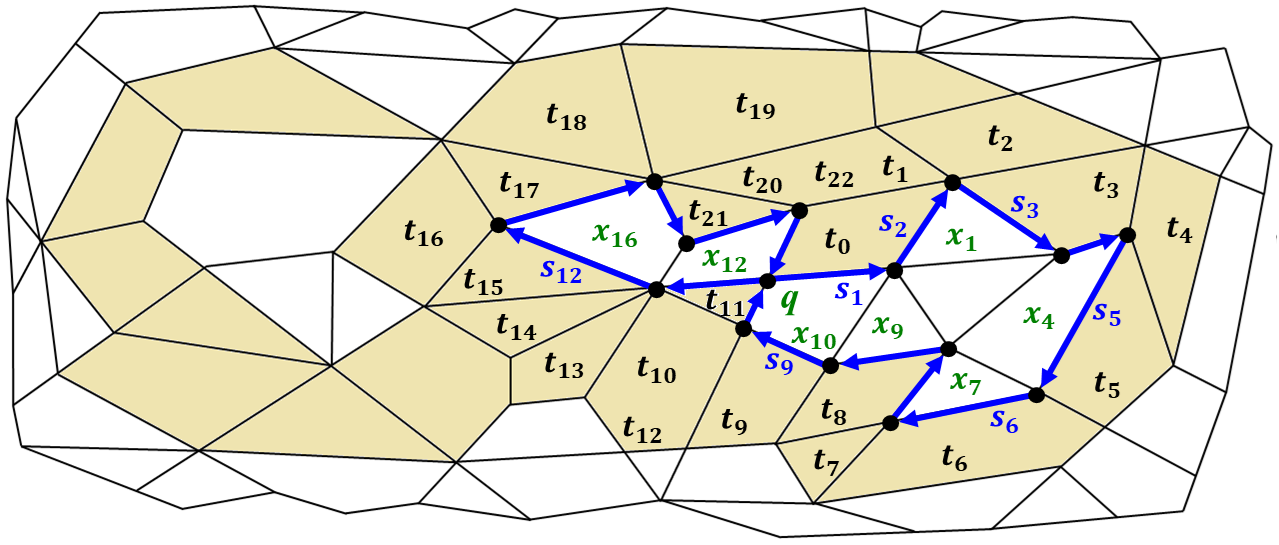}
\caption{Illustrating the proof of Theorem \ref{Thm:edge-connected-obj-contour}, the border mesh $\hbox{\textit{Cont}} = (t_0, t_1, \cdots , t_{16})$ delimits the edge-connected object against a vertex-hole. The construction of $\gamma$ starts with $r_0 = 2$, $F_0 = s_1\cup s_2$, 
$r_1 = r_2 = 0$, $F_1 = F_2 = \{ a_3\}$, $r_3 = 2$, $F_3 = s_3\cup s_4$, $r_4 = 0$, $F_4 = \{ a_5\}$, $r_5 = r_6 = 1$, $F_5 = s_5$, $F_6 = s_6$, $r_8 = 2$, $F_8 = s_7\cup s_8$. 
Up to this step, $S= (a_1, a_2, \cdots , a_{9})$. Algorithm \ref{Alg:bound-tracing-for-z(p)} stops after confirming that $t_{23} = t_0$ and $t_{24}= t_1$, $t_{23}$ provides $r_{22} = 0$, $F_{22} = \{ a_{16}\}$. From $t_{24}$ we get $r_{23} = 3 > r_0$, $F_{23} = s_{16}\cup s_{17}\cup s_{18}$, $S= (a_1, a_2, \cdots , a_{18}, a_{19})$. Updating $F_0 := F_{23}$ gives $F_0 = s_{16}\cup s_{17}\cup s_{18} = s_{16}\cup s_{1}\cup s_{2}$. Deleting $a_{19}$ and the first two points from $S$ ($r_0 =2$), it becomes the cyclic sequence $S= (a_3, a_4, a_5, a_6, \cdots , a_{17}, a_{18})$. Since $a_{17} =a_1$, $a_{18} = a_2$, $S =(a_1, a_2, \cdots , a_{15}, a_{16})$, which indicates the counterclockwise traced curve $\gamma = F_0\cup F_1\cup \cdots \cup F_{22}$.
The non-object tiles inspected by Algorithm \ref{Alg:bound-tracing-for-z(p)} form a closed vertex-path $p$. For this, $x_1 = x_2 = x_3$, $x_4 = x_5 = x_6$, $x_7 = x_8$, $x_{10} = x_{11} = q$, $x_{12} = \cdots = x_{15} = x_{22} = x_{23} = x_0$, $x_{16} = x_{17} = \cdots = x_{21}$. Hence $p= (x_1, x_4, x_7, x_9, x_{10}, x_{12}, x_{12}, x_{16}, x_{12}, x_{10})$, where $q = x_{10}$ is an edge-neighbour of $t_0$ between $x_0$ and $x_1$ in $p$.}
\label{Fig:edge-obj-for-proof-inner-contour}
\end{figure}

\begin{proof}
Similarly as for Theorem \ref{Thm:vertex-connected-obj-contour}, $F_0, F_1, \cdots , F_n$ and $S$ will be constructed from the tiles of \textit{Cont}, which is illustrated by the examples in Figures \ref{Fig:edge-obj-for-proof-outer-contour} and \ref{Fig:edge-obj-for-proof-inner-contour}.

\noindent (a) First assume $Z = \{ z(t): t\in\mathcal{T}\}$ as the counterclockwise orientation: each cyclic sequence $z(t) = (q_1, q_2, \cdots , q_{v(t)})$ contains all edge-neighbours of $t$, each $q_i$ has a common side $w_i$ with $t$, $(w_1, w_2, \cdots , w_{v(t)})$ describes a counterclockwise tracing of $fr(t)$.

\noindent (b) Algorithm \ref{Alg:bound-tracing-for-z(p)} finds edge-neighbours $t_0\in \mathcal{C}$ and $q\in \mathcal{D}$ via scanning an appropriate finite set $\mathcal{N}$ that contains $\mathcal{C}$ and all edge-neighbours of all tiles of $\mathcal{C}$. Let $s_1$ be the common side of $t_0$ and $q$, denote its endpoints by $a_1, a_2$ such that $t_0$ lies to the left of $\overrightarrow{a_1a_2}$ and $q$ to the right. Then $\overrightarrow{a_1a_2}$ belongs to the counterclockwise tracing of $fr(t_0)$, $a_1,a_2$ are the first points for the list $S$. In what follows, $S$ will be expanded until reaching the final cyclic sequence $S=(a_1, a_2, a_3, \cdots , a_k)$, where for each $i\in\{ 1, 2, \cdots , k\}$, $a_i, a_{i+1}\in S$ are the endpoints of a side of an object tile $t$, such that $t$ lies to the left of $\overrightarrow{a_i a_{i+1}}$ and some non-object tile to the right.

\begin{figure}
\centering
\includegraphics[height=3.5cm]{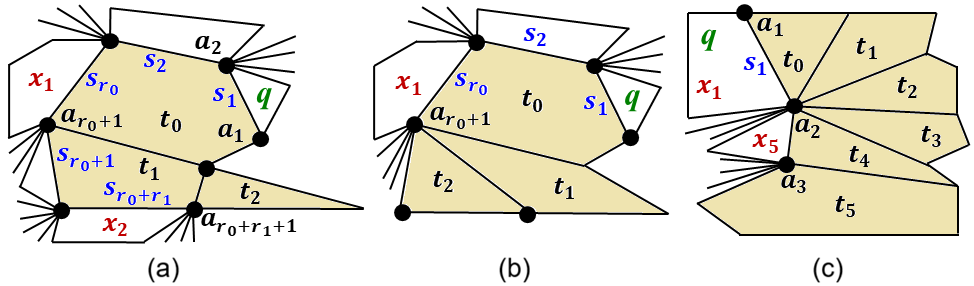}
\caption{Starting situations for a border mesh, illustrating part (d) of the proof of Theorem \ref{Thm:edge-connected-obj-contour}. \textbf{(a)} $r_0=3$, $x_1$ precedes $t_1$ in $z(t_0)$, $x_1$ and $t_1$ share the vertex $a_{r_0+1}$, $F_1$ has $r_1=2$ sides, $x_2$ precedes $t_2$ in $z(t_1)$, $x_2$ and $t_2$ share the vertex $a_{r_0+r_1+1}$. The non-object tile that shares the side $s_{r_0+1}$ with $t_1$ ensures a vertex-path from $x_1$ to $x_2$. \textbf{(b)} Finding $t_2$ ($m=1$) provides $r_1=0$, $F_1 = \{ a_{r_0+1}\}$, $x_2 = x_1$. \textbf{(c)} $r_0=1$, $r_1=0$, $x_1=q$ precedes $t_1$ in $z(t_0)$, $x_1$ and $t_1$ share the vertex $a_{r_0+1}$. For $m=1,2$, $t_0$ remains the last tile of \textit{Cont} that contributes a side to $\gamma$, $r_2 = r_3 = 0$, $F_1 = F_2 = F_3 = \{ a_{r_0+1}\} = \{ a_2\}$, $x_2 = x_3 = x_4 = x_1$. For $m=4$, we find $t_5$, $r_4=1$, $F_4 = s_2 = \overline{a_2a_3}$ and $x_5$, which precedes $t_5$ in $z(t_4)$ and is a vertex-neighbour both of $t_5$ and $x_1$.}
\label{Fig:edge-obj-for-proof-neighbour_inD}
\end{figure}

\noindent (c) There exists $t_1\in \hbox{\textit{Cont}}$, $t_1\neq t_0$, since $\mathcal{C}$ is edge-connected and has at least two tiles. To find $t_1$, Algorithm \ref{Alg:bound-tracing-for-z(p)} locates $q$ in $z(t_0) = (q_1= q, q_2, \cdots , q_{v(t_0)})$, then examines $q_2, q_3, \cdots $, until detecting $t_1$ as the first object tile:
for some $r_0$, $q_1, q_2, \cdots , q_{r_0}\not\in \mathcal{C}$ but $q_{r_0+1} = t_1$, $q=q_1$ implies $r_0\geq 1$. The directed graph edge $(t_0,t_1)$ uniquely determines the border mesh $\hbox{\textit{Cont}} =(t_0, t_1, t_2, \cdots , t_n)$ to be determined by Algorithm \ref{Alg:bound-tracing-for-z(p)}. 

Each tile in $z(t_0)$ has a common side with $t_0$, $s_1 = q\cap t_0$, denote $s_2 = q_2\cap t_0$, $\cdots $, $s_{r_0} = q_{r_0}\cap t_0$. These sides are consecutive in counterclockwise tracing the Jordan curve $fr(t_0)$, and each of them also belongs to a non-object tile. But $q_{r_0+1}\cap t_0 = t_1\cap t_0$ is the common side of two object tiles. Let $S=(a_1, a_2, \cdots , a_{r_0}, a_{r_0+1})$ be the ordered sequence of endpoints of $s_1, s_2, \cdots , s_{r_0}$, such that $t_0$ lies to the left of $\overrightarrow{a_ia_{i+1}}$, $i\in\{ 1,2, \cdots , r_0\}$. Then $S$ indicates a tracing of the curve $F_0 = s_1\cup s_2\cup \cdots \cup s_{r_0}$.

Due to the orientation $Z$, $(q= q_1, q_2, \cdots , q_{r_0}, q_{r_0+1}= t_1)$ is a vertex-path, $a_{i+1}\in q_i\cap q_{i+1}$ for $i\in\{ 1, 2, \cdots , r_0 \}$. Since $q, q_2, \cdots , q_{r_0}\in \mathcal{T}\setminus \mathcal{C}$ and $q\in \mathcal{D}$, all these tiles belong to the vertex-component $\mathcal{D}$ of $\mathcal{T}\setminus \mathcal{C}$. Thus, $t_1$ has the vertex-neighbour $x_1 = q_{r_0}\in \mathcal{D}$.

\noindent (d) For $m\geq 1$, the current last tile $t_m$ of \textit{Cont} has already provided $r_{m-1}\geq 0$, $F_{m-1}$, the sequence $S$ with last point $a_{r_0 + r_1 + \cdots + r_{m-1} +1}$, and $x_{m}\in\mathcal{D}$, which is the predecessor of $t_m$ in $z(t_{m-1})$ and a vertex-neighbour of $t_m$. The next tile $t_{m+1}\in\hbox{\textit{Cont}}$ is found by Algorithm \ref{Alg:bound-tracing-for-z(p)} as the first object tile while inspecting $z(t_m) = (t_{m-1} = q_1, q_2, \cdots , q_{v(t_m)})$, beginning with $q_2$, where the $q_i$'s now denote the edge-neighbours of $t_m$. For some $j\geq 2$, $t_{m+1} = q_j$, and, if $j\geq 3$ then $q_2, q_3, \cdots , q_{j-1}\not\in \mathcal{C}$. Define $r_m = j-2$. In the special case that $q_2, \cdots , q_{v(t_m)}\not\in \mathcal{C}$, $t_{m+1}= q_{v(t_m)+1} = q_1 = t_{m-1}$, $t_m$ is an end tile of $\mathcal{C}$. 

\noindent (d-1) If $j=2$, $r_m=0$, then $a_{r_0 + r_1 + \cdots + r_{m-1} +1}$ is a common vertex of $t_{m-1}$, $x_m$, $t_m$ and $t_{m+1}$, see Figure \ref{Fig:edge-obj-for-proof-neighbour_inD}(b)(c). In this case, define $F_m$ as the single point set $F_m= \{ a_{r_0 + r_1 + \cdots + r_{m-1} +1}\}$, let $S$ remaining the same with its last point $a_{r_0 + r_1 + \cdots + r_{m-1} +1}$, and let $x_{m+1} = x_m$. Then $x_{m+1}\in \mathcal{D}$ is a vertex-neighbour of $t_{m+1}$.   

\noindent (d-2) If $j\geq 3$, $r_m\geq 1$, then denote the sides $s_{r_0 + r_1 + \cdots + r_{m-1} +1} = q_2\cap t_m$, $s_{r_0 + r_1 + \cdots + r_{m-1} +2} = q_3\cap t_m$, $\cdots $, $s_{r_0 + r_1 + \cdots + r_{m-1} + r_m} = q_{j-1}\cap t_m$, which are subsequent in counterclockwise tracing $fr(t_m)$. Define $F_m =$ $s_{r_0+r_1+\cdots +r_{m-1}+1}$ $\cup $ $s_{r_0+r_1+\cdots +r_{m-1}+2}$ $\cup \cdots \cup $ $s_{r_0+r_1+\cdots +r_{m-1}+r_m}$, and update $S$ by adding the endpoints $a_{r_0+r_1+\cdots +r_{m-1}+2}$, $\cdots$, $a_{r_0+r_1+\cdots +r_{m-1}+r_m}$, $a_{r_0+r_1+\cdots +r_{m-1}+r_m +1}$. Then $S$ indicates a tracing of $F_0\cup F_1\cup \cdots \cup F_m$, since the vertex $a_{r_0+r_1+\cdots +r_{m-1}+1}$ connects $F_m$ with $F_{m-1}$. $F_m$ consists of $r_m\geq 1$ sides which contribute to the curve $\gamma$ under construction. The non-object tile $x_{m+1} = q_{j-1}$ is a vertex-neighbour of $t_{m+1}$, because both tiles share the vertex $a_{r_0+r_1+\cdots +r_m+1}$. 

By construction, $a_{r_0 + r_1 + \cdots + r_{m-1} +1}$ is a common vertex of $x_m\in\mathcal{D}$, $q_1= t_{m-1}$ and $t_m$ and hence also of $q_2$. Moreover, $q_2$ and $q_3$ share the vertex $a_{r_0 + r_1 + \cdots + r_{m-1} +2}$, $q_3$ and $q_4$ share the vertex $a_{r_0 + r_1 + \cdots + r_{m-1} +3}$, etc., until $q_{j-2}$ and $q_{j-1}$ share the vertex $a_{r_0 + r_1 + \cdots + r_{m-1} +r_m}$. Figure \ref{Fig:edge-obj-for-proof-neighbour_inD}(a) illustrates this for $m=1$. Hence there is a vertex-path from $x_m$ to $x_{m+1}$ in $(\mathcal{T}\setminus \mathcal{C} )$, implying that $x_m$ and $x_{m+1}$ belong to the same vertex-component $\mathcal{D}$ of $(\mathcal{T}\setminus \mathcal{C} )$. As a result, $t_{m+1}$ has the vertex-neighbour $x_{m+1}\in \mathcal{D}$.

\noindent (e) Algorithm \ref{Alg:bound-tracing-for-z(p)} stops after confirming $t_{n+1}= t_0$ and $t_{n+2}= t_1$, then $F_{n+1}$ can be constructed from $t_{n+2}$ as $F_{n+1} =$ $s_{r_0+r_1+\cdots +r_{n}+1}$ $\cup $ $s_{r_0+r_1+\cdots +r_{n}+2}$ $\cup \cdots \cup $ $s_{r_0+r_1+\cdots +r_{n}+r_{n+1}}$, the vertex $a_{r_0+r_1+\cdots +r_{n}+r_{n+1}+1}$ is shared by $F_{n+1}$ and $F_{n+2}$. Note that $F_{n+1}$ is not a single point since it contains the side $s_1$ of $t_{n+1} =t_0$. The uniqueness of \textit{Cont} implies $F_{n+2} = F_1$, hence $a_{r_0+r_1+\cdots +r_{n}+r_{n+1}+1} = a_{r_0+1}$. 

Since $q$ was an arbitrary edge-neighbour of $t_0$, it is possible that $s_1\neq s_{r_0+r_1+\cdots +r_{n}+1}$, then $F_{n+1}\neq F_0$. Even so, the $r_0$ sides of $t_0$ used in (c) to construct $F_0$, are the last sides among the $r_{n+1}$ sides forming $F_{n+1}$. Therefore, $F_0$ has to be updated as $F_0 := F_{n+1}$. After adding the endpoints of the sides of $F_{n+1}$ to $S$, it corresponds to a closed curve, but it repeats the last point $a_{r_0+r_1+\cdots +r_{n}+r_{n+1}+1}$ and the first points $a_1, a_2, \cdots , a_{r_0}$, which have to be deleted from $S$. Finally, $S$ becomes a cyclic sequence of $k= r_1 + \cdots + r_n + r_{n+1}$ points, which represents the closed polygonal curve $\gamma =$ $F_0\cup $ $F_1\cup \cdots \cup $ $F_{n}$ that contains $k$ sides of object tiles. Figures \ref{Fig:edge-obj-for-proof-outer-contour} and \ref{Fig:edge-obj-for-proof-inner-contour} show examples.

$S = (a_{r_0+1}$, $a_{r_0+2},$ $\cdots ,$ $a_{r_0+r_1},$ $a_{r_0+r_1+1},$ $\cdots ,$ $a_{r_0+r_1+r_2},$ $a_{r_0+r_1+r_2+1},$ $\cdots ,$ $a_{r_0+r_1+\cdots +r_n},$
 $a_{r_0+r_1+\cdots +r_n+1},$ $a_{r_0+r_1+\cdots +r_n+2},$ $\cdots ,$ $a_{r_0+r_1+\cdots +r_n+r_{n+1}})$ is the final cyclic sequence if $r_i\geq 1$ for all $i\in\{ 1,2,\cdots n\}$. In general, if $r_i=0$ for some such $i$, $F_i$ is a single point that is a common vertex of $t_{i-1}$, $t_i$ and $t_{i+1}$, then $F_i$ contributes neither a tile side to $\gamma$ nor a new point to $S$, so, no points $a_{r_0+\cdots +r_{i-1}+1},$ $a_{r_0+\cdots +r_{i-1}+2},$ $\cdots ,$ $a_{r_0+\cdots +r_{i-1}+r_i}$ appear in $S$.

\noindent (f) By construction, $\gamma$ is a polygonal weakly simple curve made of tile sides, each of ones belongs to some $t\in\hbox{\textit{Cont}}\subset \mathcal{C}\subset (\mathcal{T}\setminus \mathcal{D})$ and to some $t'\in\mathcal{D}\subset (\mathcal{T}\setminus \mathcal{C})$, hence $\gamma \subset fr(\vert\mathcal{C}\vert )\cap  fr(\vert\mathcal{D}\vert )$ which proves (3). $S$ contains the endpoints of all these sides and determines a tracing of $\gamma$. For each $a_j, a_{j+1}\in S$, $t\in \hbox{\textit{Cont}}\subset \mathcal{C}$ lies to the left, and $t'\in\mathcal{D}$ lies to the right, of $\overrightarrow{a_ja_{j+1}}$. For every $i\in\{ 0,1,\cdots ,n\}$, $F_i$ belongs to the curve $fr(t_i)$. When $F_i$ contains a side, tracing $F_i$ due to $S$ belongs to the counterclockwise tracing of $fr(t_i)$. As a consequence, $\gamma$ is counterclockwise traced if $\mathcal{D}$ is the background of $\mathcal{C}$, but clockwise traced if $\mathcal{D}$ is an edge-hole of $\mathcal{C}$, which completes to show (1) and (2) for the counterclockwise orientation $Z$. Affirmation (4), that each tile of \textit{Cont} belongs to $\mathcal{C}$ and has a vertex-neighbour in $\mathcal{D}$, was explicitly shown above in (c) and (d).

\noindent (g) The whole proof for the case that $Z = \{ z(t): t\in\mathcal{T}\}$ is the clockwise orientation, would be analogous. The construction of $\gamma$ then starts denoting the endpoints of $s_1$, being a common side of $t_0$ and $q$, by $a_1, a_2$, such that $t_0$ lies to the right of $\overrightarrow{a_1a_2}$ and $q$ to the left, then $\overrightarrow{a_1a_2}$ belongs to the clockwise traced Jordan curve $fr(t_0)$. For each $j\geq 2$, the points $a_j\in S$ satisfy that an object tile lies to the right of $\overrightarrow{a_ja_{j+1}}$ and a tile of $\mathcal{D}$ to the left. As a result, $S$ indicates a tracing of each curve $F_i$ (that contains a side), $i\in\{ 0,1,\cdots ,n\}$, as belonging to the clockwise tracing of the Jordan curve $fr(t_i)$.

\end{proof}

We mention that the proof in \cite{WiederholdMatos2025} of affirmations on \textit{Cont} (obtained in the edge-adjacency graph) as in Theorem \ref{Thm:edge-connected-obj-contour} takes the curve $\gamma '$ constructed from $\hbox{\textit{Cont}}'$ obtained in the vertex-adjacency graph, and then includes tiles to obtain \textit{Cont} as a completed version of $\hbox{\textit{Cont}}'$. This technique works under the hypothesis in \cite{WiederholdMatos2025} that $(\mathcal{T}\setminus \mathcal{C})$ is edge-connected, then $fr(\vert\mathcal{C}\vert )$ is a Jordan curve. The same idea would not serve to prove our present Theorem \ref{Thm:edge-connected-obj-contour}, where the weakly simple curve $fr(\vert\mathcal{C}\vert )$ can touch itself, to enclose an edge-hole that is not a vertex-hole. For example, in Figure \ref{Fig:edge-obj-for-proof-outer-contour}, $\hbox{\textit{Cont}}'$ contains the segment $(t_{27}, t_{28}, t_9, t_{10})$, whose completion to an edge-path by adding object tiles sharing the vertex $a_1$, is not possible.

Now we will show that for any connected object $\mathcal{C}$ and component $\mathcal{D}$ of $\mathcal{T}\setminus\mathcal{C}$, the border mesh \textit{Cont} determined by Algorithm \ref{Alg:bound-tracing-for-z(p)} when working in $G$ and starting with any edge-neighbours $t_0\in\mathcal{C}$ and $q\in\mathcal{D}$, is always the same, equivalently, it surrounds the whole object if $\mathcal{D}$ is the background, or, encloses the entire hole $\mathcal{D}$. We will use the curve $\gamma$ constructed from \textit{Cont} in the proofs of Theorems \ref{Thm:vertex-connected-obj-contour} and \ref{Thm:edge-connected-obj-contour}, the uniqueness of \textit{Cont} is equivalent to $fr(\vert\mathcal{D}\vert ) = \gamma$. Note that $fr(\vert\mathcal{D}\vert )\subset fr(\vert\mathcal{C}\vert )$, because, if $\mathcal{C}$ has the background $B(\mathcal{C})$ and holes $\mathcal{D}_1, \mathcal{D}_2, \cdots , \mathcal{D}_l$, then $fr(\vert\mathcal{C}\vert ) = fr(\vert B(\mathcal{C})\vert ) \cup fr(\vert\mathcal{D}_1\vert ) \cup fr(\vert\mathcal{D}_2\vert ) \cup\cdots\cup fr(\vert\mathcal{D}_l\vert )$.  

\begin{theorem}
\label{Thm:contour-unique-equal-to-fr(D)}
Let $G=(\mathcal{T},A,Z)$ be an oriented graph on a polygonal tiling $\mathcal{T}$ with the vertex- or edge-adjacency $A$ and the counterclockwise or clockwise orientation $Z$. Denote by $A'$ the edge- (resp., vertex-) adjacency if $A$ is the vertex- (resp., edge-) adjacency. Let $\mathcal{C}\subset \mathcal{T}$ be an $A$-connected object with at least two tiles and $\mathcal{D}\subset \mathcal{T}$ an $A'$-component of $\mathcal{T}\setminus \mathcal{C}$. Assume that $\hbox{\textit{Cont}} =(t_0, t_1, t_2, \cdots , t_n)$ is the border mesh determined by Algorithm \ref{Alg:bound-tracing-for-z(p)}, working in $G$ and starting with edge-neighbours $t_0\in\mathcal{C}$ and $q\in\mathcal{D}$. If $\gamma = F_0 \cup F_1 \cup \cdots \cup F_n$ is the curve constructed from \textit{Cont} in the proof of the corresponding Theorem \ref{Thm:vertex-connected-obj-contour} or \ref{Thm:edge-connected-obj-contour}, the following properties hold.

\noindent (1) \textit{Cont} completely surrounds the object if $\mathcal{D}$ is the background, or, encloses the entire hole $\mathcal{D}$, in the sense that $\gamma = fr(\vert\mathcal{D}\vert ) = fr(\vert\mathcal{D}\vert )\cap fr(\vert\mathcal{C}\vert )$.

\noindent (2) For fixed adjacency $A$, orientation $Z$, object $\mathcal{C}$ and complementary component $\mathcal{D}$, any border mesh determined by Algorithm \ref{Alg:bound-tracing-for-z(p)}, working in $G$ and starting with arbitrary edge-neighbours $t_0'\in\mathcal{C}$ and $q'\in\mathcal{D}$, coincides with \textit{Cont}, up to a shifting of the cyclic sequence $(t_0, t_1, t_2, \cdots , t_n)$.  

\noindent (3) $\gamma $ is a closed weakly simple curve that intersects itself only in finitely many points. 

\end{theorem}

\begin{proof} 

\noindent (1): Suppose that $Z = \{ z(t), t\in\mathcal{T}\}$ is the counterclockwise orientation. The proof for the clockwise orientation would be analogous. 
By Theorems \ref{Thm:vertex-connected-obj-contour} and \ref{Thm:edge-connected-obj-contour}, $\gamma$ is a weakly simple polygonal curve and $\gamma \subset fr(\vert\mathcal{D}\vert )\cap fr(\vert\mathcal{C}\vert ) = fr(\vert\mathcal{D}\vert )$. Moreover, $\gamma = \overline{a_1a_2}\cup \overline{a_2a_3} \cup \cdots \overline{a_{k-1}a_k}\cup \overline{a_ka_1}$ is a union of tile sides. For each $i\in\{ 1,2,\cdots , k\}$, including $a_{k+1}=a_1$, $\overline{a_ia_{i+1}} = c\cap d$ for tiles $c\in \hbox{\textit{Cont}}\subset\mathcal{C}$ and $d\in\mathcal{D}$, where $c$ lies to the left of $\overrightarrow{a_ia_{i+1}}$, and $d$ lies to the right of $\overrightarrow{a_ia_{i+1}}$. Denote by $R$ the bounded region enclosed by $\gamma$. To prove that $fr(\vert\mathcal{D}\vert ) \subset \gamma $, assume that this is false, i.e., there exists $x\in fr(\vert\mathcal{D}\vert )\setminus \gamma $. We will deduce that this causes a contradiction.

\begin{figure}
\centering
\includegraphics[height=2.6cm]{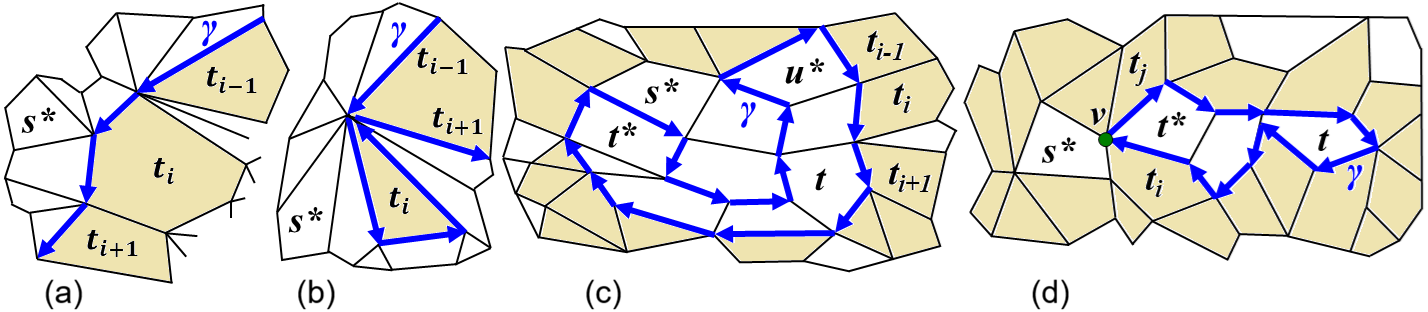}
\caption{Illustrating the proof of Theorem \ref{Thm:contour-unique-equal-to-fr(D)}, object tiles are shaded, $\mathcal{C}$ is vertex-connected in (a),(b),(c) and edge-connected in (d), $t_i$ is an end tile of $\mathcal{C}$ in (b), $\mathcal{D}$ is the background in (a),(b), $\mathcal{D}$ is a hole in (c),(d).}
\label{Fig:proof-unique-contour}
\end{figure}

\noindent (a) If $\mathcal{D}$ is the background of $\mathcal{C}$, all tiles of \textit{Cont} lie inside $R$. The assumption means that \textit{Cont} does not surround the whole object, i.e., there exists a tile $s\in\mathcal{C}$ that lies outside $R$. Since $\mathcal{C}$ is $A$-connected and contains \textit{Cont}, there is an $A$-path in $\mathcal{C}$ from any tile of \textit{Cont} to $s$. Such $A$-path must cross $\gamma$ to leave $R$, hence it contains $A$-adjacent tiles $t_i\in \hbox{\textit{Cont}}\subset \mathcal{C}$, $i\in\{ 0,1,\cdots , n\}$, and $s^*\in \mathcal{C}\setminus R$.

If $t_i$ and $s^*$ are edge-neighbours, which is ensured if $A$ is the edge-adjacency, $t_i\cap s^*$ is a tile side belonging to $\gamma$, then $t_i\in \hbox{\textit{Cont}}$ implies that $s^*\in \mathcal{D}$, which is a contradiction.

If $t_i$ and $s^*$ only share a common vertex then $A$ is the vertex-adjacency. Due to the proof of Theorem \ref{Thm:vertex-connected-obj-contour}, for the successive tiles $t_{i-1}, t_i, t_{i+1}\in\hbox{\textit{Cont}}$, $\gamma$ traces the last side provided by $t_{i-1}$, then follows $r\geq 1$ sides of $t_i$ due to counterclockwise tracing $fr(t_i)$, and then continues with the first side contributed to $\gamma$ by $t_{i+1}$, see Figure \ref{Fig:proof-unique-contour}(a)(b). Since $s^*\not\in R$, $s^*$ is one of the vertex-neighbours of $t_i$ that are inspected by Algorithm \ref{Alg:bound-tracing-for-z(p)} to find $t_{i+1}$. Hence $s^*\not\in\mathcal{C}$, which is a contradiction.

\noindent (b) If $\mathcal{D}$ is a hole of $\mathcal{C}$, the interiors of all tiles of  \textit{Cont} lie outside $R$.

\noindent (b-1) No object tile lies inside $R$. 
To verify this, suppose to the contrary that there exists $u\in\mathcal{C}$ lying inside $R$. Since $\mathcal{C}$ is $A$-connected, there is an $A$-path inside $\mathcal{C}$ from $u$ to any tile of \textit{Cont}. This path must cross $\gamma$ to leave $R$, i.e., there exists $A$-adjacent object tiles $u^*$ lying inside $R$ and $t_i\in \hbox{\textit{Cont}}$, $i\in\{ 0,1,\cdots , n\}$. 

If $u^*$ and $t_i$ are edge-neighbours, which is guaranteed if $A$ is the edge-adjacency, $u^*\cap t_i$ is a tile side belonging to $\gamma$, hence $u^*\in\mathcal{D}$, which is a contradiction. 
If $u^*$ and $t_i$ only have a common vertex, $A$ is the vertex-adjacency, as in Figure \ref{Fig:proof-unique-contour}(c). Then, for the contour tiles $t_{i-1}, t_i, t_{i+1}$, $u^*\not\in R$ implies that $u^*$ is one of the $A$-neighbours of $t_i$ inspected by Algorithm \ref{Alg:bound-tracing-for-z(p)} to find $t_{i+1}$, hence $u^*\not\in\mathcal{C}$, which is a contradiction.

\noindent (b-2) Due to the assumption, let $x\in fr(\vert\mathcal{D}\vert ) = fr(\vert\mathcal{D}\vert ) \cap fr(\vert\mathcal{C}\vert )$ such that $x\not\in\gamma $. Then there exist $t\in\mathcal{C}\setminus\hbox{\textit{Cont}}$ and $s\in\mathcal{D}$ such that $x\in t\cap s$. If $s$ lies inside $R$, $t\not\in \hbox{\textit{Cont}}$ implies that $t$ lies inside $R$, which contradicts (b-1). In consequence, $s$ lies outside $R$, i.e., $R$ does not cover the hole $\mathcal{D}$.
Since $\mathcal{D}$ is $A'$-connected, $s$ can be reached by an $A'$-path in $\mathcal{D}$ starting from any tile of $\mathcal{D}\cap R$. Such $A'$-path crosses $\gamma$ to leave $R$, hence it contains $A'$-neighbours $s^*\in\mathcal{D}\setminus R$ and $t^*\in \mathcal{D}\cap R$, in particular, $s^*\not\in \mathcal{C}$. 

If $s^*$ and $t^*$ are edge-neighbours, which is guaranteed if $A'$ is the edge-adjacency, $s^*\cap t^*$ is a tile side belonging to $\gamma$, then $t^*\in \mathcal{D}\cap R$ implies that $s^*\in\mathcal{C}$, which is a contradiction.
If $s^*$ and $t^*$ only share a common vertex $v$, $A'$ is the vertex- and $A$ is the edge-adja\-cen\-cy. Due to the proof of Theorem \ref{Thm:edge-connected-obj-contour}, \textit{Cont} is a closed edge-path, and for some $e\in\{ 1,2,\cdots , k\}$, $v$ is the common vertex of $\overline{a_ea_{e+1}}$ and $\overline{a_{e+1}a_{e+2}}$ that bound tiles $t_i$ and $t_j$ of \textit{Cont}, $j\geq i+1$, see Figure \ref{Fig:proof-unique-contour}(d). \textit{Cont} contains an edge-path of all object tiles lying in clockwise order around $v$ and sharing $v$, from $t_i$ to $t_j$, passing through $s^*$, hence $s^*\in\mathcal{C}$, which is a contradiction.

\noindent (2): The affirmation in (1) means that for fixed $\mathcal{C}$, $\mathcal{D}$ and orientation $Z$, the resulting border mesh is always the same, regardless of the pair of edge-neighbours $t_0\in\mathcal{C}$, $q\in\mathcal{D}$ which Algorithm \ref{Alg:bound-tracing-for-z(p)} uses to start. This uniqueness clearly holds up to a shifting of the cyclic sequence of tiles that represents \textit{Cont}. So, in fact, (1) and (2) are equivalent. 

\noindent (3) The curve $\gamma $ is made of sides of object tiles. That $\gamma$ intersects itself only in finitely many points, means that it does not pass twice through any tile side. The latter is true because all tiles of $\mathcal{T}$ are simple polygons and hence non-degenerated, the frontier $fr(t)$ of each $t\in\mathcal{T}$ is a Jordan curve. Thus, $\vert\mathcal{C}\vert$ does not have one-dimensional parts that could force $\gamma $ to pass twice through some side of an object tile.

\end{proof}

Generalizing the concept introduced in \cite{WiederholdMatos2025} for hole-free objects, Theorem \ref{Thm:contour-unique-equal-to-fr(D)} justifies the definition of a contour as the unique special border mesh that delimits a connected object from any of its complementary components, as follows.

\begin{definition}
\label{Def:contour-found-by-Alg}
Let $G=(\mathcal{T},A,Z)$ be an oriented adjacency graph of a polygonal tiling $\mathcal{T}$ with the vertex- or edge-adjacency $A$ and the counterclockwise or clockwise orientation $Z$. Denote by $A'$ the edge- (resp., vertex-) adjacency if $A$ is the vertex- (resp., edge-) adjacency. Suppose that $\mathcal{C}\subset \mathcal{T}$ is an $A$-connected object with at least two tiles, and $\mathcal{D}$ is an $A'$-component of $\mathcal{T}\setminus \mathcal{C}$. 
If $Z$ is the counterclockwise orientation, the border mesh of $\mathcal{C}$ found by Algorithm \ref{Alg:bound-tracing-for-z(p)}, working in $G$ and starting with edge-neighbours $t_0\in \mathcal{C}$ and $q\in \mathcal{D}$, is called

\noindent \textbf{--} a \textbf{contour} or \textbf{\textit{$A$-contour}} of $\mathcal{C}$ with respect to $\mathcal{D}$,

\noindent \textbf{--} an \textbf{outer contour} of $\mathcal{C}$ if $\mathcal{D}$ is the background of $\mathcal{C}$,

\noindent \textbf{--} an \textbf{inner contour} of $\mathcal{C}$ if $\mathcal{D}$ is a hole of $\mathcal{C}$.

\noindent In the same way, the terms for a \textbf{reversed contour} of $\mathcal{C}$ are defined if $Z$ is the clockwise orientation. The $A$-contour, or reversed $A$-contour, of $\mathcal{C}$ with respect to $\mathcal{D}$, may be denoted by $\hbox{\textit{Cont}}(\mathcal{C},\mathcal{D})$. 

\end{definition}

If $A$ is the edge-adjacency (resp., the vertex-adjacency), the terms of (outer or inner) \textbf{\textit{edge-contour}} (resp., \textbf{\textit{vertex-contour}}) will be employed. Any reversed contour can be obtained by reversing the order of the tiles of a contour. 
If $A$ is the edge-adjacency, each border mesh of $\mathcal{C}$ is a contour, since Algorithm \ref{Alg:bound-tracing-for-z(p)} naturally starts with edge-neighbours $t_0\in \mathcal{C}$ and $q\in \mathcal{D}$. But for the vertex-adjacency $A$, contours are special border meshes, whereas other border meshes are not guaranteed to surround the object or a hole \cite{WiederholdMatos2025}. 

Recall that Algorithm \ref{Alg:bound-tracing-for-z(p)} works in a finite subset $\mathcal{N}\subset \mathcal{T}$ which contains $\mathcal{C}$ and all $A$-neighbours, including those belonging to the background, of object tiles. This guarantees that the outer contour of $\mathcal{C}$ is correctly determined, although Algorithm \ref{Alg:bound-tracing-for-z(p)} cannot review the whole infinite background $B(\mathcal{C})$. In fact, it only needs to find or to inspect tiles of $B(\mathcal{C})$ that are $A$-neighbours of tiles of $\mathcal{C}$, but all these tiles belong to $\mathcal{N}$. Clearly $\mathcal{N}$ also contains all holes of $\mathcal{C}$.

Contours are closed paths of object tiles, such paths not necessarily are simple, since an object may have end tiles or narrow parts where the contour must pass twice. For example, $t_{18} = t_8$ in the outer vertex-contour in Figure \ref{Fig:vertex-obj-for-proof-outer-contour}, the inner vertex-contour in Figure \ref{Fig:vertex-obj-for-proof-inner-contours} is simple, $t_{15} = t_3$ and $t_{11} = t_7$ in the outer edge-contour in Figure \ref{Fig:edge-obj-for-proof-outer-contour}, $t_{12} = t_{10}$ and $t_{22} = t_{20} = t_1$ ($t_0, t_{11}$ are end tiles) in the inner edge-contour in Figure \ref{Fig:edge-obj-for-proof-inner-contour}.

\begin{figure}
\centering
\includegraphics[height=2.5cm]{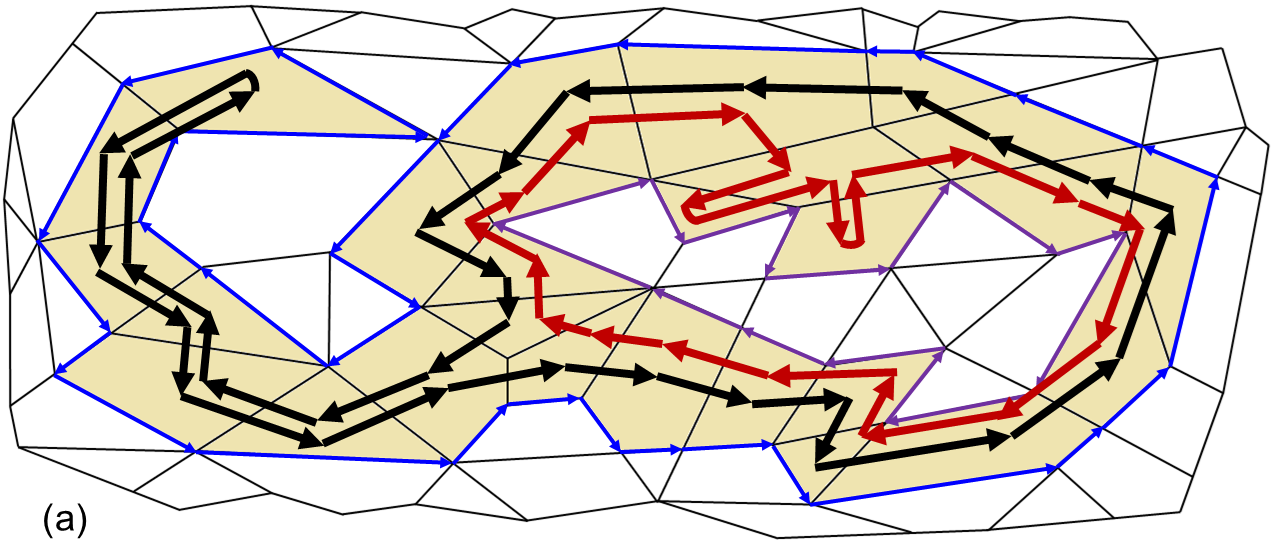}
\includegraphics[height=2.5cm]{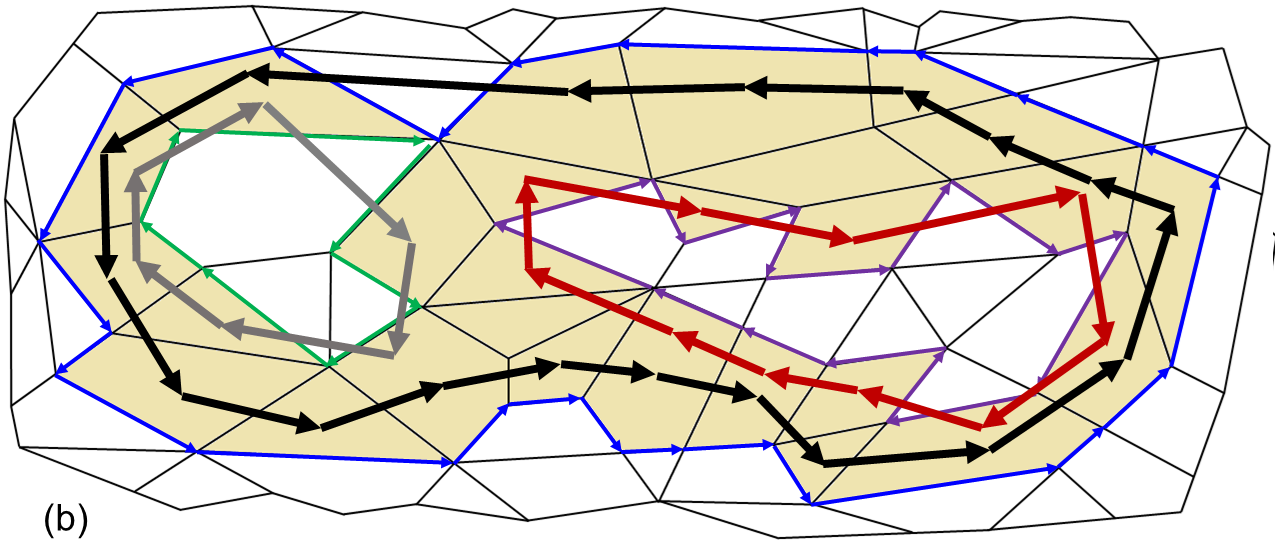}
\caption{The object $\mathcal{C}$ from Figures \ref{Fig:edge-obj-for-proof-outer-contour} and \ref{Fig:edge-obj-for-proof-inner-contour} is shown in (a) with its edge-contours for the counterclockwise orientation: the outer contour is drawn black and its curve $\gamma$ (generated as in the proof of Theorem \ref{Thm:edge-connected-obj-contour}) in blue, the inner contour is depicted brown and $\gamma$ in purple. For the same orientation, (b) presents the vertex-contours of $\mathcal{C}$, the object now has two holes. The contours are depicted in black, gray and brown, each one with its curve $\gamma$, generated due to the proof of Theorem \ref{Thm:vertex-connected-obj-contour}, drawn in blue, green and purple, respectively.}
\label{Fig:edge-obj-edge-and-vertex-contours}
\end{figure}

If $\mathcal{C}$ is edge-connected, it is also vertex-connected. When Algorithm \ref{Alg:bound-tracing-for-z(p)} works with the edge-adjacency, the outer edge-contour $\hbox{\textit{Cont}}_1$ is obtained. But Algorithm \ref{Alg:bound-tracing-for-z(p)} can also use the vertex-adjacency to obtain the outer vertex-contour $\hbox{\textit{Cont}}_2$. In general, $\hbox{\textit{Cont}}_1$ and $\hbox{\textit{Cont}}_2$ are distinct. Whereas the (infinite) background of $\mathcal{C}$ is connected for both adjacencies, the structure of holes, being $A'$-components of $(\mathcal{T}\setminus \mathcal{C} )$, generally depends on the adjacency considered for $\mathcal{C}$. Figure \ref{Fig:edge-obj-edge-and-vertex-contours} shows an example.

\section{Duality between the vertex- and edge-adjacencies in contour properties}
\label{Sect:Properties-contours}

The contour properties exposed in this section are consequences of the theorems of the last section and illustrate the duality between the vertex- and edge-adjacencies.

\begin{theorem}
\label{Thm:contour-has-neighbour-outside}
Let $G=(\mathcal{T},A,Z)$ be an oriented graph on a polygonal tiling $\mathcal{T}$ with the vertex- or edge-adjacency $A$ and the counterclockwise or clockwise orientation $Z$. Denote by  $A'$ the edge-adjacency (resp., vertex-adjacency) if $A$ is the vertex-adjacency (resp. edge-adjacency). Assume that $\mathcal{C}\subset \mathcal{T}$ is an $A$-connected object with at least two tiles, $\mathcal{D}$ is an $A'$-component of $(\mathcal{T}\setminus \mathcal{C})$, 
$\hbox{\textit{Cont}}(\mathcal{C},\mathcal{D})$ is the $A$-contour or reversed $A$-contour of $\mathcal{C}$ with respect to $\mathcal{D}$, and $t\in\mathcal{T}$. 

\noindent (1) If $A$ is the vertex-adjacency, then $t\in \hbox{\textit{Cont}}(\mathcal{C},\mathcal{D})$ if and only if $t$ belongs to $\mathcal{C}$ and has an edge-neighbour in $\mathcal{D}$. 

\noindent (2) If $A$ is the edge-adjacency, then $t\in \hbox{\textit{Cont}}(\mathcal{C},\mathcal{D})$ if and only if $t$ belongs to $\mathcal{C}$ and has a vertex-neighbour in $\mathcal{D}$.
\end{theorem}

\begin{proof}
Let $Z$ be the counterclockwise orientation. The proof for the clockwise orientation would be analogous.

\noindent (1) Let $A$ be the vertex-adjacency. For $t\in \hbox{\textit{Cont}}(\mathcal{C},\mathcal{D})$, the proof of Theorem \ref{Thm:vertex-connected-obj-contour} showed that $t\in \mathcal{C}$ and $t$ has an edge-neighbour in $\mathcal{D}$. Conversely, if $t\in \mathcal{C}$ has an edge-neighbour $q\in \mathcal{D}$, starting Algorithm \ref{Alg:bound-tracing-for-z(p)} with $t$ and $q$, it finds a border mesh of $\mathcal{C}$ that contains $t$ and, by Theorem \ref{Thm:contour-unique-equal-to-fr(D)}, coincides with $\hbox{\textit{Cont}}(\mathcal{C},\mathcal{D})$. Hence $t\in \hbox{\textit{Cont}}(\mathcal{C},\mathcal{D})$.

\noindent (2) Let $A$ be the edge-adjacency. For $t\in \hbox{\textit{Cont}}(\mathcal{C},\mathcal{D})$, the proof of Theorem \ref{Thm:edge-connected-obj-contour} showed that $t\in \mathcal{C}$ and $t$ has a vertex-neighbour in $\mathcal{D}$. 

Now suppose that $t\in \mathcal{C}$ has a vertex-neighbour $q\in \mathcal{D}$. Then $t\cap q\subset fr(\vert\mathcal{D}\vert )$, which by Theorem \ref{Thm:contour-unique-equal-to-fr(D)}, coincides with the curve $\gamma$ constructed from $\hbox{\textit{Cont}}(\mathcal{C},\mathcal{D})$ in the proof of Theorem \ref{Thm:edge-connected-obj-contour}. If $t$ and $q$ are edge-neighbours, the tile side $t\cap q$ belongs to $\gamma$, then $q\in \mathcal{D}$ implies $t\in \hbox{\textit{Cont}}(\mathcal{C},\mathcal{D})$. 
For the case that $t$ and $q$ only shares a vertex $w$, recall that $\gamma$ is representable by a cyclic sequence $(a_1, a_2, \cdots , a_k)$ of endpoints of tile sides. Since $w\in\gamma$, for some $i\in\{ 1,\cdots , k\}$, $w= \overline{a_ia_{i+1}}\cap \overline{a_{i+1}a_{i+2}}$, where these sides bound tiles $t_i, t_j\in \hbox{\textit{Cont}}(\mathcal{C},\mathcal{D})$, respectively, $j\geq i$. Then the edge-path in $\hbox{\textit{Cont}}(\mathcal{C},\mathcal{D})$ from $t_i$ to $t_j$ of all tiles sharing the vertex $w$ and appearing in clockwise sense around $w$, contains $t$, hence $t\in \hbox{\textit{Cont}}(\mathcal{C},\mathcal{D})$. As example, consider $t=t_2$, $q=x_1$, $t_i=t_0$, $t_j=t_3$, $w=a_3$ in Figure \ref{Fig:edge-obj-for-proof-outer-contour}, or, the case of $t= t_8 = t_i= t_j$, $q=x_4$, $w=a_8$ in Figure \ref{Fig:edge-obj-for-proof-inner-contour}. 

\end{proof}

\begin{proposition}
\label{Prop:path-around-contour}
Let $G=(\mathcal{T},A,Z)$ be an oriented graph on a polygonal tiling $\mathcal{T}$ with the vertex- or edge-adjacency $A$ and the counterclockwise orientation $Z$. Denote by $A'$ the edge-adjacency (resp., vertex-adjacency) if $A$ is the vertex-adjacency (resp., edge-adjacency). Let $\mathcal{C}\subset \mathcal{T}$ be an $A$-connected object with at least two tiles, $\mathcal{D}$ an $A'$-component of $(\mathcal{T}\setminus \mathcal{C} )$, and \textit{Cont} the $A$-contour, or the reversed $A$-contour, of $\mathcal{C}$ with respect to $\mathcal{D}$.
Then the set of all non-object tiles inspected by Algorithm \ref{Alg:bound-tracing-for-z(p)} to determine \textit{Cont} forms a closed $A'$-path $p$ in $\mathcal{D}$. A tile $x$ belongs to $p$  if and only if $x\in\mathcal{D}$ and $x$ has an $A$-neighbour $t\in\mathcal{C}$, in fact, $t\in\hbox{\textit{Cont}}$. 
\end{proposition}

\begin{proof} Let $Z$ be the counterclockwise orientation and $\hbox{\textit{Cont}} = (t_0, t_1, t_2, \cdots , t_n)$ the $A$-contour. The proof for the counterclockwise orientation and the reversed $A$-contour would be analogous.

By Theorem \ref{Thm:contour-unique-equal-to-fr(D)}, $fr(\vert\mathcal{D}\vert ) = \gamma$, which is the closed weakly simple polygonal curve constructed from \textit{Cont} in the proofs of Theorems \ref{Thm:vertex-connected-obj-contour} and \ref{Thm:edge-connected-obj-contour} as $\gamma = F_0\cup F_1\cup \cdots \cup F_{n}$, where for $i\in\{ 0, 1, \cdots , n\}$, $F_i$ contains $r_i\geq 0$ sides of the tile $t_i$. The curve $\gamma$ also is represented as the cyclic sequence $S =(a_1, a_2, \cdots , a_k)$ of the endpoints of the tile sides in $F_0, F_1, \cdots , F_{n}$. For every $a_i, a_{i+1}\in S$, $\overline{a_ia_{i+1}} = t\cap t'$ for some $t\in\hbox{\textit{Cont}}\subset \mathcal{C}$ and some $t'\in\mathcal{D}$, where $t$ lies to the left of $\overrightarrow{a_ia_{i+1}}$, and $t'$ lies to the right of $\overrightarrow{a_ia_{i+1}}$. 

\noindent (1) Let $A$ be the vertex-adjacency. Due to the proof of Theorem \ref{Thm:vertex-connected-obj-contour}, the set $P$ of non-object tiles inspected by Algorithm \ref{Alg:bound-tracing-for-z(p)} to find \textit{Cont}, contains the tiles $x_1, x_2, \cdots , x_k\in \mathcal{D}$, where for each $i\in\{ 1,2,\cdots , k\}$, $x_i\cap t = s_i$ for some $t\in\hbox{\textit{Cont}}$. Moreover, for every $i\in\{ 1,2,\cdots , k\}$, $P$ includes all tiles that belong to an edge-path in $\mathcal{D}$ from $x_i$ to $x_{i+1}$ and share the vertex $s_i\cap s_{i+1}$, this path contains only $x_i$ and $x_{i+1}$ if they are edge-neighbours. $P$ does not contain other tiles of $\mathcal{D}$. Hence, the desired edge-path $p$ can be initialized as $p= (x_1)$. Then, for $i=1, 2, \cdots, k$, taking $x_{k+1}= x_1$, construct $p$ as follows: 
If $x_i\neq x_{i+1}$ and they are edge-neighbours then add $x_{i+1}$ to the list $p$.
If $x_i\neq x_{i+1}$ and they are not edge-neighbours, and $(x_i, h_1, h_2, \cdots , h_d, x_{i+1})$, $d\geq 1$, is the edge-path of all tiles of $\mathcal{D}$ that share the vertex $s_i\cap s_{i+1}$, then add $h_1, h_2, \cdots , h_d, x_{i+1}$, in this order, to the list $p$.
Finally, deleting the last tile $x_1$ from $p$, one obtains the closed edge-path $p=(p_1, p_2, \cdots , p_l)$, where $p_l$ is an edge-neighbour of $p_1 = x_1$. 

By construction of $p$, each $x\in p$ has a vertex-neighbour in $\hbox{\textit{Cont}}\subset\mathcal{C}$. Conversely, if $x\in\mathcal{D}$ has a vertex-neighbour $t\in\mathcal{C}$ then, by Theorem \ref{Thm:contour-unique-equal-to-fr(D)}, $x\cap t$ is a common vertex or side of both tiles belonging to $fr(\vert \mathcal{D}\vert ) = \gamma$, which implies $x\in p$ and $t\in\hbox{\textit{Cont}}$.

\noindent (2) If $A$ is the edge-adjacency, the set $P$ of non-object tiles inspected by Algorithm \ref{Alg:bound-tracing-for-z(p)} to find \textit{Cont} only contains tiles of $\mathcal{D}$ that are edge-neighbours of contour tiles. Following the order of tile sides in $\gamma$, generated in the proof of Theorem \ref{Thm:edge-connected-obj-contour}, the elements of $P$ can be collected in a list $p$. For this, initialize $p= (y_1)$, where $y_1\in\mathcal{D}$ and $y_1\cap t_0= s_1$. Then, for $i=1, 2, \cdots, k-1$, defining $y_i\in\mathcal{D}$ such that $y_i\cap t= s_i$ for some $t\in\hbox{\textit{Cont}}$, add $y_{i+1}$ to the list $p$ whenever $y_i\neq y_{i+1}$. This yields $p= (p_1, p_2, \cdots , p_l)$ with $p_1=y_1$, $l\leq k$, define $p_{l+1}= p_1$. For each $j\in\{1, 2, \cdots, l\}$, $p_j= y_i$ for some $i\in\{1, 2, \cdots, k\}$ and $p_{j+1} = y_w$, where $y_i = y_{i+1} = y_{i+2} = \cdots = y_{w-1}$ but $y_w\neq y_i$. The corresponding sides $s_{w-1}$ and $s_w$ share the vertex $a_{w-1}$, which then also is shared by $p_j$ and $p_{j+1}$. In consequence, $p_j$ and $p_{j+1}$ are vertex-neighbours, hence $p$ is a closed vertex-path.

By construction of $p$, each $x\in p$ has an edge-neighbour in $\hbox{\textit{Cont}}\subset\mathcal{C}$. Conversely, if $x\in\mathcal{D}$ has an edge-neighbour $t\in\mathcal{C}$, using Theorem \ref{Thm:contour-unique-equal-to-fr(D)}, then $x\cap t\subset fr(\vert \mathcal{D}\vert ) = \gamma$, which implies that $x\in p$ and $t\in\hbox{\textit{Cont}}$.

\end{proof}

\begin{figure}
\centering
\includegraphics[height=3.2cm]{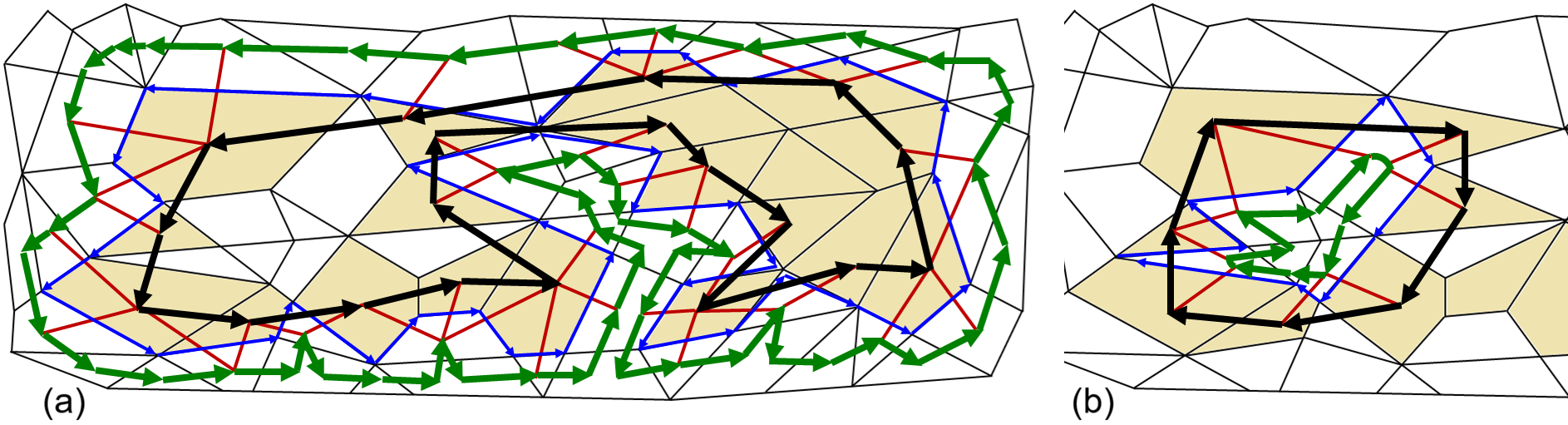}
\vskip0.1cm
\includegraphics[height=3.1cm]{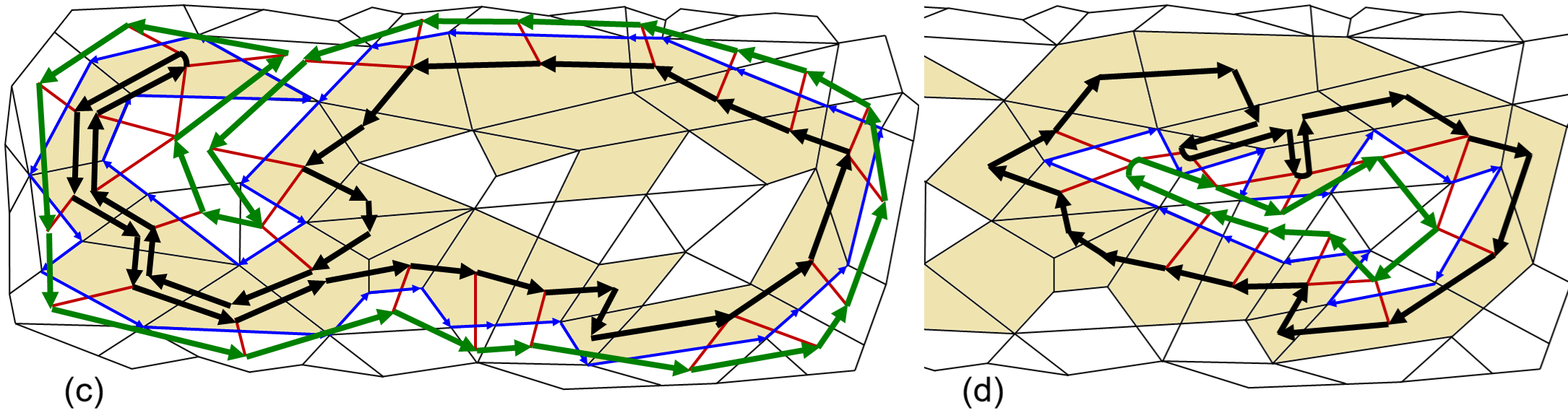}
\caption{In (a),(b), the edge-path $p$ from Proposition \ref{Prop:path-around-contour} around the outer and an inner vertex-contour of the object from Figures \ref{Fig:vertex-obj-for-proof-outer-contour},\ref{Fig:vertex-obj-for-proof-inner-contours} is drawn in green colour, the contours in black. Every contour tile is connected with each of its edge-neighbours belonging to $p$ by a brown line segment. Note that $p$ contains tiles that are vertex- but not edge-neighbours of contour tiles. Similarly, (c),(d) show the vertex-path (green) around the outer and the inner edge-contour (black) of the edge-connected object from Figures \ref{Fig:edge-obj-for-proof-outer-contour},\ref{Fig:edge-obj-for-proof-inner-contour}.}
\label{Fig:vertex-and-edge-obj-both-contours-pathP}
\end{figure}

The closed $A'$-path $p$ around each $A$-contour constructed in the proof of Proposition \ref{Prop:path-around-contour} is illustrated in Figure \ref{Fig:vertex-and-edge-obj-both-contours-pathP}, although it was already mentioned in Figures \ref{Fig:vertex-obj-for-proof-outer-contour}, \ref{Fig:vertex-obj-for-proof-inner-contours}, \ref{Fig:edge-obj-for-proof-outer-contour}, \ref{Fig:edge-obj-for-proof-inner-contour}. The tracing sense of $p$ follows the order of the contour tiles and the tracing of the corresponding weakly simple curve $\gamma$. 

For an $A$-connected object $\mathcal{C}$ and $A'$-component $\mathcal{D}\subset (\mathcal{T}\setminus \mathcal{C})$, Algorithm \ref{Alg:bound-tracing-for-z(p)} can be used not only to determine the (reversed) $A$-contour of $\mathcal{C}$ with respect to $\mathcal{D}$, but also to find the (reversed) $A'$-contour of $\mathcal{D}$ with respect to $\mathcal{C}$, whenever the latter is well-defined. 
For a hole $\mathcal{D}$ of $\mathcal{C}$, the (reversed) $A'$-contour $\hbox{\textit{Cont}}(\mathcal{D} , \mathcal{C})$ is well-defined since both sets are finite, Algorithm \ref{Alg:bound-tracing-for-z(p)} can find it working with the $A'$-adjacency and the object $\mathcal{D}$, then $\hbox{\textit{Cont}}(\mathcal{D} , \mathcal{C})$ coincides with the (reversed) outer $A'$-contour of $\mathcal{D}$. If $\mathcal{D}$ is the background, $\hbox{\textit{Cont}}(B(\mathcal{C}) , \mathcal{C})$ is not defined, but $\mathcal{C}$ can be seen as an $A$-hole of an appropriate finite $A'$-connected set $\mathcal{B}\subset B(\mathcal{C})$ which surrounds $\mathcal{C}$, and then the (reversed) contour $\hbox{\textit{Cont}}(\mathcal{B} , \mathcal{C})$ is well-defined.

In digital image processing practise, finding the (reversed) contour $\hbox{\textit{Cont}}(\mathcal{D} , \mathcal{C})$ can be performed by applying Algorithm \ref{Alg:bound-tracing-for-z(p)} to the object $\mathcal{D}$ in the inverted version of the original binary image, using the $A'$-adjacency and the appropriate orientation. The following theorem describes the relations between the contours of $\mathcal{C}$ with respect to its complementary components and the contours of these components with respect to $\mathcal{C}$. 

\begin{theorem}
\label{Thm:contours-of-complement}
Let $G=(\mathcal{T},A,Z)$ be an oriented graph on a polygonal tiling $\mathcal{T}$ with the vertex- or edge-adjacency $A$ and the counterclockwise or clockwise orientation $Z$. Denote by  $A'$ the edge-adjacency (resp., vertex-adjacency) if $A$ is the vertex-adjacency (resp. edge-adjacency). Assume that $\mathcal{C}\subset \mathcal{T}$ is an $A$-connected object with at least two tiles, $\mathcal{D}$ is an $A'$-component of $(\mathcal{T}\setminus \mathcal{C})$, and \textit{Cont} is the $A$-contour, or reversed $A$-contour, of $\mathcal{C}$ with respect to $\mathcal{D}$. Let $p$ be the closed $A'$-path formed by all non-object tiles inspected by Algorithm \ref{Alg:bound-tracing-for-z(p)} to find \textit{Cont}, constructed in the proof of Proposition \ref{Prop:path-around-contour}.

\noindent (1) Let $\mathcal{D}$ be a hole of $\mathcal{C}$. Then, if \textit{Cont} is the $A$-contour, $p$ coincides with the reversed $A'$-contour of $\mathcal{D}$ with respect to $\mathcal{C}$. If \textit{Cont} is the reversed $A$-contour, $p$ coincides with the $A'$-contour of $\mathcal{D}$ with respect to $\mathcal{C}$.

\noindent (2) Let $\mathcal{B}$ be an $A'$-connected finite subset of the background $B(\mathcal{C})$, such that $\mathcal{B}$ contains every tile $t\in B(\mathcal{C})$ that has an $A$-neighbour in $\mathcal{C}$. Then, if \textit{Cont} is the outer $A$-contour, $p$ coincides with the reversed $A'$-contour of $\mathcal{B}$ with respect to $\mathcal{C}$. If \textit{Cont} is the reversed outer $A$-contour, $p$ coincides with the $A'$-contour of $\mathcal{B}$ with respect to $\mathcal{C}$.

\end{theorem}

\begin{proof} For both (1) and (2), the case that \textit{Cont} is the reversed $A$-contour, is completely analogous to that \textit{Cont} is the $A$-contour. Therefore, we only treat the case that \textit{Cont} is the $A$-contour, so, let $Z$ be the counterclockwise orientation. 

Denote by $\hbox{\textit{Cont}}(\mathcal{C},\mathcal{D}) = (t_1,\cdots , t_n)$ the $A$-contour of $\mathcal{C}$ with respect to $\mathcal{D}$, by $\hbox{\textit{Cont}}(\mathcal{D},\mathcal{C})$ the $A'$-contour of $\mathcal{D}$ with respect to $\mathcal{C}$, and by $\overline{\hbox{\textit{Cont}}(\mathcal{D},\mathcal{C})}$ the reversed $A'$-contour of $\mathcal{D}$ with respect to $\mathcal{C}$.

\noindent (a) If $\mathcal{D}$ is a hole of $\mathcal{C}$, both sets are finite, hence Algorithm \ref{Alg:bound-tracing-for-z(p)} finds $\overline{\hbox{\textit{Cont}}(\mathcal{D},\mathcal{C})}$ and $\hbox{\textit{Cont}}(\mathcal{D},\mathcal{C})$ when working with the $A'$-adjacency and the object $\mathcal{D}$.
If $\mathcal{D} = B(\mathcal{C})$, $\mathcal{C}$ can be seen as an $A$-hole of $B(\mathcal{C})$, or, of certain finite $A'$-connected subset $\mathcal{B}$ of $B(\mathcal{C})$. To determine $\overline{\hbox{\textit{Cont}}(\mathcal{B},\mathcal{C})}$ or $\hbox{\textit{Cont}}(\mathcal{B},\mathcal{C})$, Algorithm \ref{Alg:bound-tracing-for-z(p)} works with the object $\mathcal{B}$. By Theorem \ref{Thm:contour-has-neighbour-outside}, a tile $t\in \mathcal{B}$ belongs to $\hbox{\textit{Cont}}(\mathcal{B},\mathcal{C})$ (equally, to $\overline{\hbox{\textit{Cont}}(\mathcal{B},\mathcal{C})}$) if and only if $t$ has an $A$-neighbour in $\mathcal{C}$. Hence, to guarantee that the contour can be found, $\mathcal{B}$ needs to contain each $q\in B(\mathcal{C})$ that is an $A$-neighbour of some tile of $\mathcal{C}$, which precisely is assumed in (2). As a result, whenever $\mathcal{B}$ satisfies the assumptions of (2), both $\hbox{\textit{Cont}}(\mathcal{B},\mathcal{C})$ and $\overline{\hbox{\textit{Cont}}(\mathcal{B},\mathcal{C})}$ are well-defined and do not depend on the specific selection of $\mathcal{B}$.

\noindent (b) By Proposition \ref{Prop:path-around-contour}, $p$ is a closed $A'$-path, where $x\in\mathcal{T}$ belongs to $p$ if and only if $x\in\mathcal{D}$ and $x$ has an $A$-neighbour $t\in\mathcal{C}$. For the case that $\mathcal{D}$ is a hole of $\mathcal{C}$, Theorem \ref{Thm:contour-has-neighbour-outside} implies that $x\in p$ is equivalent to  $x\in\overline{\hbox{\textit{Cont}}(\mathcal{D},\mathcal{C})}$, and to $x\in\hbox{\textit{Cont}}(\mathcal{D},\mathcal{C})$. If $\mathcal{D} = B(\mathcal{C})$, it follows that $x\in p$ is equivalent to $x\in\overline{\hbox{\textit{Cont}}(\mathcal{B},\mathcal{C})}$, and to  $x\in\hbox{\textit{Cont}}(\mathcal{B},\mathcal{C})$. 
 
\noindent (c) The proofs of Theorems \ref{Thm:vertex-connected-obj-contour}, \ref{Thm:edge-connected-obj-contour} and Proposition \ref{Prop:path-around-contour} show that the local situation around a current contour tile $t_i$, in the procedure to find $t_{i+1}$ and in the construction of the path $p$, depends on the adjacency $A$ but not on the fact whether $\mathcal{D}$ is a hole or the background of $\mathcal{C}$. Therefore, the remaining analysis on whether the tracing sense of $p$ corresponds to $\hbox{\textit{Cont}}(\mathcal{D},\mathcal{C})$ or to $\overline{\hbox{\textit{Cont}}(\mathcal{D},\mathcal{C})}$, is the same for $\mathcal{D}$ being a hole or the background and can be performed locally. For this, we will use the construction of $p$ and the curve $\gamma = (s_1, s_2, \cdots , s_k)$ used in the proof of Proposition \ref{Prop:path-around-contour}.

\noindent (c-1) If $A$ is the vertex-adjacency, $p = (p_1, p_2, \cdots , p_l)$ is a closed edge-path. Only the following situations are possible for $p_i, p_{i+1}\in p$:

\noindent \textbf{--} There is $t\in \hbox{\textit{Cont}}(\mathcal{C},\mathcal{D})$ such that $p_i\cap t = s_j$, $p_{i+1}\cap t = s_{j+1}$, $j\in\{ 1,\cdots , k\}$, where $s_j= \overline{a_ja_{j+1}}$ and $s_{j+1}$ are sides of $t$ due to the counterclockwise tracing of $fr(t)$. 

\noindent \textbf{--} $p_i, p_{i+1}$ are edge-neighbours of distinct tiles $t_r, t_{r+1}\in \hbox{\textit{Cont}}(\mathcal{C},\mathcal{D})$, $r\in \{ 1,\cdots , n\}$, such that $p_i\cap t_r = s_j$, $p_{i+1}\cap t_{r+1} = s_{j+1}$, $j\in \{ 1,\cdots , k\}$. 

\noindent \textbf{--} There is $t\in \hbox{\textit{Cont}}(\mathcal{C},\mathcal{D})$ such that, for some $j\in \{ 1,\cdots , k\}$, $p_i\cap t = s_j$, and $p_{i+1}$ only shares the vertex $a_j$ with $t$, or, $p_{i+1}\cap t = s_j$, and $p_i$ only shares the vertex $a_j$ with $t$.

In all cases, $s_j$ and $p_i\cap p_{i+1}$ turn out as successive sides of the polygon $p_i$ due to the clockwise tracing of the curve $fr(p_i)$. This implies that $p_i, p_{i+1}$ are consecutive tiles in the reversed contour $\overline{\hbox{\textit{Cont}}(\mathcal{D},\mathcal{C})}$. As a result, $p= \overline{\hbox{\textit{Cont}}(\mathcal{D},\mathcal{C})}$.

\noindent (c-2) If $A$ is the edge-adjacency, $p = (p_1, p_2, \cdots , p_l)$ is a closed vertex-path, and for any $p_i, p_{i+1}\in p$, there exist $t, t'\in \hbox{\textit{Cont}}(\mathcal{C},\mathcal{D})$ such that $p_i\cap t = s_j = \overline{a_ja_{j+1}}$ and $p_{i+1}\cap t' = s_{j+1}$, $j\in \{ 1,\cdots , k\}$. Denote by $\overline{z(p_i)}$ the cyclic sequence of all vertex-neighbours of $p_i$ due to the clockwise orientation.

\noindent \textbf{--} If $t=t'$ then $s_j$ and $s_{j+1}$ are sides of $t$ that are successive in the counterclockwise tracing of the curve $fr(t)$. 

\noindent \textbf{--} If $t\neq t'$ and they are edge-neighbours then $t=t_r, t'=t_{r+1}$, for some $r\in \{ 1,\cdots , n\}$.

\noindent \textbf{--} If $t\neq t'$ and they are not edge-neighbours then, for some $r\in \{ 1,\cdots , n\}$ and $w\geq 2$, $\hbox{\textit{Cont}}(\mathcal{C},\mathcal{D})$ contains the sequence $(t=t_r, t_{r+1}, \cdots , t_{r+w}=t')$, and all these tiles share the vertex $a_{j+1}$.

In all cases, $p_i$ and $p_{i-1}$ share the vertex $a_j$, $p_{i-1}$ is an edge-neighbour of some $t''\in \hbox{\textit{Cont}}(\mathcal{C},\mathcal{D})$, and $t''$ is the successor of $p_{i-1}$ in $\overline{z(p_i)}$. Hence, $p_{i+1}$ is found as the first tile of $\mathcal{D}$ when the tiles of $\overline{z(p_i)}$ are inspected, starting with $t''$. Thus, $p_i, p_{i+1}$ are consecutive tiles in $\overline{\hbox{\textit{Cont}}(\mathcal{D},\mathcal{C})}$. This implies that $p= \overline{\hbox{\textit{Cont}}(\mathcal{D},\mathcal{C})}$.

\end{proof}

As another consequence of Proposition \ref{Prop:path-around-contour} and Theorem \ref{Thm:contour-unique-equal-to-fr(D)}, all non-object tiles inspected by Algorithm \ref{Alg:bound-tracing-for-z(p)} to find the $A$-contour $\hbox{\textit{Cont}}(\mathcal{C},\mathcal{D})$, belong to $\mathcal{D}$. Hence, $\hbox{\textit{Cont}}(\mathcal{C},\mathcal{D})$ does not at all depend on tiles lying in other complementary components of $\mathcal{C}$. This implies Corollary \ref{Cor:same-contour-changes-ouside-D}, where the finiteness of the subset of $B(\mathcal{C})$ in (3) is needed because Algorithm \ref{Alg:bound-tracing-for-z(p)} can only work on finite sets of tiles.

\begin{corollary}
\label{Cor:same-contour-changes-ouside-D}
Let $G=(\mathcal{T},A,Z)$ be an oriented graph on a polygonal tiling $\mathcal{T}$ with the vertex- or edge-adjacency $A$ and the counterclockwise or clockwise orientation $Z$. Suppose that  $A'$ is the edge-adjacency (resp. vertex-adjacency) if $A$ is the vertex-adjacency (resp., edge-adjacency). Let $\mathcal{C}\subset \mathcal{T}$ be an $A$-connected object with at least two tiles and $\mathcal{D}$ an $A'$-component of $(\mathcal{T}\setminus \mathcal{C})$. Assume that $B(\mathcal{C})$ is the $A'$-background of $\mathcal{C}$, $\mathcal{D}_1, \mathcal{D}_2, \cdots , \mathcal{D}_k$ are the $A'$-holes of $\mathcal{C}$, and $\hbox{\textit{Cont}}(\mathcal{C},\mathcal{D})$ is the $A$-contour, or the reversed $A$-contour, of $\mathcal{C}$ with respect to $\mathcal{D}$. 

\noindent (1) $\hbox{\textit{Cont}}(\mathcal{C},B(\mathcal{C})) = \hbox{\textit{Cont}}(\mathcal{C}',B(\mathcal{C}))$, if $\mathcal{C}'$ is the union of $\mathcal{C}$ with any union of its holes.

\noindent (2) For arbitrary $i\in\{ 1,2,\cdots , k\}$, $\hbox{\textit{Cont}}(\mathcal{C},\mathcal{D}_i) = \hbox{\textit{Cont}}(\mathcal{C}',\mathcal{D}_i)$, if $\mathcal{C}'$ is the union of $\mathcal{C}$ with its holes, excepted $\mathcal{D}_i$. 

\noindent (3) $\hbox{\textit{Cont}}(\mathcal{C},\mathcal{D}_i) = \hbox{\textit{Cont}}(\mathcal{C}',\mathcal{D}_i)$, if $\mathcal{C}'$ is the union of $\mathcal{C}$ with any finite subset of $B(\mathcal{C})$. 
\end{corollary}

\section{Conclusion and Future Work}
\label{Sect:Conclusion}

This article develops theoretical foundations for the definition and finding of contours, which are parts of the border of a digital object given as a connected set of polygonal tiles, where connectivity is based on the vertex- or edge-adjacency. It is proved that a contour is unique and well-defined in the sense that it surrounds the whole object or the entire hole of an object. Several contour properties are shown that illustrate the duality between the vertex- and edge-adjacencies, or, the relation between a contour of an object $\mathcal{C}$ with respect to a hole or the background $\mathcal{D}$ and the reversed contour of $\mathcal{D}$ with respect to $\mathcal{C}$. Our proofs deliberately make use of geometric properties of the tiling and of the closed weakly simple curve $\gamma$, whose tracing explicitly is constructed from each contour, and which turns out to coincide with the topological frontier $fr(\vert \mathcal{D}\vert )\subset fr(\vert \mathcal{C}\vert )$, where $\vert \mathcal{D}\vert $ is the subset of $\mathbb{R}^2$ given as the union of all tiles of $\mathcal{D}$. The oriented adjacency graph is an essential tool to obtain the contours, but the properties of the tiling embedded in the Euclidean plane allows to understand how a contour separates an object from a hole or the background. 

The next step in theoretical studies would focus on multiple objects. Also the considering of other adjacencies and orientations is possible. Future work includes the design and implementation of practical versions of Algorithm \ref{Alg:bound-tracing-for-z(p)} to find all contours, in particular, for tilings of regular triangles or hexagons. We are also interested in finding potential applications of contours to analyse digital images or other types of data that can be modelled as sets of general polygonal tiles.



\bibliographystyle{splncs04}
\bibliography{Biblio_BorderTheoryPolygTiling_2026}


\end{document}